\documentclass[sigconf]{acmart}
\usepackage{enumitem}
\usepackage{graphicx}
\usepackage{xcolor}
\usepackage{xspace}
\newcommand{\etal}{et~al.\xspace}

\usepackage{booktabs}
\usepackage{array}

\AtBeginDocument{%
  }

\copyrightyear{2026}
\acmYear{2026}
\setcopyright{cc}
\setcctype{by}
\acmConference[DIS '26]{Designing Interactive Systems Conference}{June 13--17, 2026}{Singapore, Singapore}
\acmBooktitle{Designing Interactive Systems Conference (DIS '26), June 13--17, 2026, Singapore, Singapore}
\acmDOI{10.1145/3800645.3812965}
\acmISBN{979-8-4007-2563-0/2026/06}

\begin{document}

\title{Enhancing Slide Presentation Accessibility for Blind and Low-Vision Audiences Through Delay-Buffered Editing}

\author{Azizul Haque}
\email{ahaque3@stevens.edu}
\orcid{0009-0004-4081-7442}
\affiliation{%
  \institution{Stevens Institute of Technology}
  \city{Hoboken}
  \state{NJ}
  \country{USA}
}

\author{Jonggi Hong}
\email{jhong8@stevens.edu}
\affiliation{%
  \institution{Stevens Institute of Technology}
  \city{Hoboken}
  \state{NJ}
  \country{USA}
}

\begin{abstract}
Slide presentations are central to classrooms and conferences but remain inaccessible to blind and low vision (BLV) audiences. Presenters rarely describe visual content or announce slide changes, leaving BLV participants with fragmented access. We present a delay-buffered editing approach that trims redundant speech and inserts concise slide descriptions at transition points in recorded presentations, operating within a five‑second buffer. An exploratory study showed that trimming filler speech created sufficient space for descriptions and that added descriptions improved comprehension and orientation. Building on these findings, we developed an automated editing pipeline that processes recorded presentation videos and evaluated it with 12 BLV participants. Edited audios improved comprehension (from 50.0\% to 88.9\%), slide detection (from 16.7\% to 100\%), and recognition of visual elements, while participants also noted challenges in timing and prosody. These results establish delay-buffered editing as a promising approach for enhancing accessibility of recorded presentations with slides, and suggest design directions for future live deployment.
\end{abstract}



\begin{teaserfigure}
    \centering
    \includegraphics[width=\textwidth]{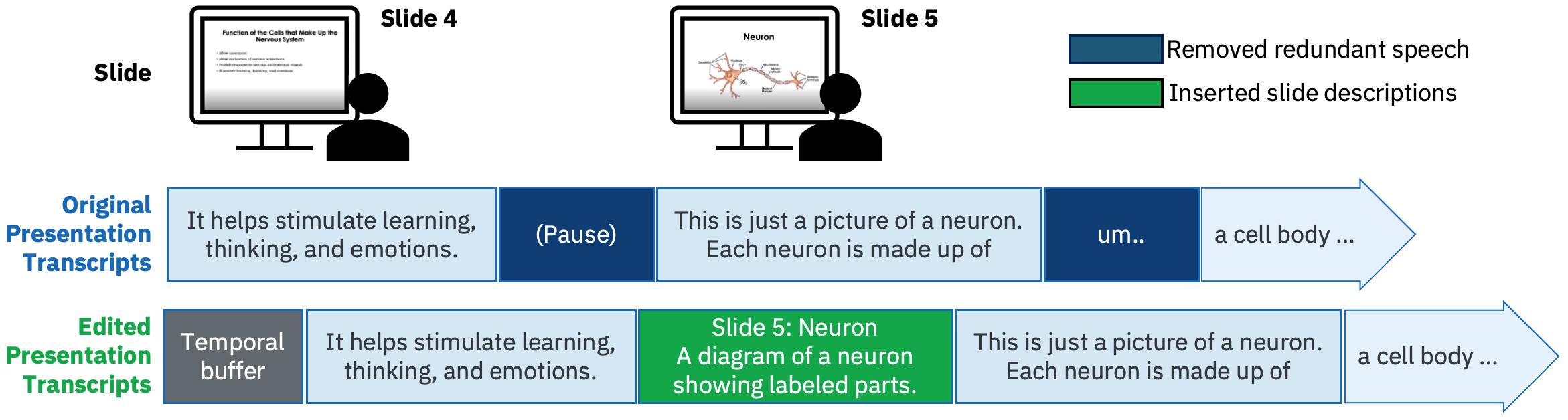}
    \caption{The system uses a short delay (gray) to identify and remove redundant segments of speech (blue texts), making room for inserting slide descriptions (green texts) aligned with presentation flow.}
    \label{fig:concept}
    \Description{A diagram showing original and edited transcripts for two slides. The original transcript (blue) contains pauses and filler words before describing a neuron slide. The edited transcript (green) shows how the system applied a short temporal buffer, removed redundant speech, and automatically inserted a concise slide description "Slide 5: Neuron — A diagram of a neuron showing labeled parts" at the exact transition. A legend indicates blue boxes represent removed redundancy and green boxes represent automatically generated slide descriptions.}
\end{teaserfigure}

\maketitle

\section{Introduction}
Live presentations are a vital medium for sharing structured visual information, yet they remain largely inaccessible to blind and low vision (BLV) audiences. Slides often contain titles, diagrams, images, or text that presenters reference only partially or not at all. While accessibility guidelines recommend that speakers describe visual content aloud and distribute accessible slide files in advance~\cite{ladner2017making, peng2021say}, these practices are inconsistently followed in real-world contexts~\cite{fan2023improving, peng2021say}.

To address this gap, researchers have proposed interactive solutions that give BLV users direct control over slide exploration during live presentations. Fan et al. introduced prototypes enabling keyboard-based navigation and spatial audio exploration of slides, which participants valued but also found cognitively demanding due to overlapping audio streams and the need for parallel attention~\cite{fan2023improving}. Other systems such as SlideCho~\cite{peng2021slidecho} allow users to flexibly explore recorded talks, while Say it All~\cite{peng2021say} focuses instead on supporting presenters in producing more accessible presentations. In parallel, research on video accessibility has shown the value of concise, well-placed scene descriptions inserted into existing media streams. For example, the Rescribe system optimized the timing and length of audio descriptions to fit within natural gaps, improving comprehension while maintaining flow~\cite{pavel2020rescribe}.

Another line of work demonstrates how introducing short temporal buffers into live communication can enable near real-time editing. In broadcasting and live captioning, brief delays allow systems to censor inappropriate speech, rephrase or compress content, and improve caption accuracy without significantly harming the perception of timeliness~\cite{krause2025conceptually}. Studies on live captions and signed interpretation likewise suggest that minimal buffering can yield more intelligible and contextually accurate output~\cite{liu2023modeling, kushalnagar2014accessibility, cokely1986effects, lasecki2013warping}. Together, these findings highlight the potential of delay-buffered approaches to restructure live content in ways that enhance accessibility. Yet, few systems have applied this strategy to presentations, where the challenge is not only to improve fluency but also to provide meaningful slide information without additional effort from the user.

Our work introduces a delay‑buffered approach for enhancing accessibility of recorded slide presentations, with design implications for future live deployment. Instead of requiring presenters to modify their delivery style, our system automatically reclaims small pockets of time by trimming redundant speech (fillers, pauses, repetitions) and inserts concise slide descriptions at transition points. A short buffer—five seconds in our implementation—creates opportunities for editing without lengthening the presentation. This approach reframes accessibility as a problem of temporal negotiation: applying a brief processing delay can enable richer access to visual content while preserving the natural flow of speech. While we evaluate this approach on recorded presentations to establish feasibility and effectiveness, the principles and findings directly inform architectural choices including buffer duration, redundancy detection algorithms, and description templates that could operate in near-real-time contexts. 

We pursued this idea in two stages. First, \textbf{an exploratory simulation study} with four blind and low-vision (BLV) participants tested whether trimming presenter speech could free enough time for slide descriptions and whether these descriptions improved comprehension for BLV participants. Findings showed that redundancy removal created sufficient opportunities for narration, and that concise descriptions significantly improved comprehension of slide content, recognition of visual elements, and awareness of transitions.
Building on these findings, we developed an automated system with a five-second delay buffer that processes recorded presentation videos to detect redundancy, remove filler content, and insert slide descriptions. We evaluated this system by applying it to six recorded presentations and testing the generated edited audios through \textbf{a formative study} with 12 BLV participants. This approach allowed us to assess the quality and effectiveness of the automated editing pipeline under controlled conditions, identify technical challenges, and establish feasibility before attempting deployment in live settings. While our evaluation used recorded videos, the system architecture and findings provide concrete design implications for future live systems.

The results from the formative study showed that edited audios substantially improved comprehension of slide content, recognition of visual elements, and awareness of slide transitions. For instance, comprehension accuracy increased from 50.0\% in the original condition to 88.9\% with edited audio, and slide transition detection improved from 16.7\% to 100.0\%. Subjective ratings echoed these gains: 77.8\% of trials in the edited condition were rated as easy to understand compared to 50.0\% in the original. At the same time, participants highlighted technical challenges, including abruptness when redundancy removal trimmed too aggressively, uninformative descriptions when slide titles were vague, and accumulated delays when presenters skipped slides quickly without speaking. These findings demonstrate both the promise of near real-time editing for accessibility and the areas requiring refinement for deployment in live contexts.  

This paper makes three contributions to presentation accessibility research: (1) Conceptual: We propose a delay-buffered editing approach that applies temporal reallocation strategies to slide presentations, enabling passive accessibility without presenter compliance or active user navigation. While delay buffering and audio description are established techniques, their application to presentations with slide-synchronized narration represents a novel integration that addresses unique constraints of structured visual talks. (2) Empirical: We present evidence from two complementary studies---an exploratory simulation study ($N=4$) establishing feasibility and a systematic formative study with an automated implementation ($N=12$)---demonstrating substantial improvements in comprehension (50.0\% to 88.9\% accuracy), slide awareness (16.7\% to 100\% detection), and subjective ratings, while documenting technical challenges and failure modes. This empirical validation with BLV participants provides concrete evidence for the effectiveness of delay-buffered accessibility interventions. (3) Technical and Design: We provide detailed documentation of our automated implementation, including slide detection algorithms, description generation pipelines, and redundancy removal techniques, along with a systematic analysis of failure modes (animations, rapid skipping, prosodic integration). We derive design implications for temporal buffering strategies, auditory separation techniques, and customization needs that inform future work on real-time accessibility systems for presentations and related visual communication contexts. Together, these contributions establish delay-buffered editing as a viable approach for presentation accessibility and provide a foundation for future systems that balance real-time constraints with enriched access to visual content.

\section{Related Work}
Prior research on accessibility and real-time communication informs our approach. We review four areas most relevant to this work: accessibility of slide presentations, video editing and audio description, near real‑time editing methods that leverage temporal buffering, and multimodal interface design and screen reading.

\subsection{Accessibility of Slide Presentations}  
Making presentations accessible to BLV audiences often depends heavily on presenter behavior. Guidelines from accessibility standards and advocacy groups recommend practices such as verbally describing visuals, providing meaningful slide titles, and distributing accessible slide decks in advance \cite{ladner2017making}. However, multiple studies have shown that these practices are inconsistently followed in both academic and professional contexts, with BLV audiences frequently reporting difficulty keeping track of slide changes and missing critical visual information \cite{fan2023improving, peng2021say, wu2022building}.  

To address these barriers, researchers have proposed systems that give BLV users more independent access to slides. Fan \etal developed prototypes enabling audiences to navigate slide content non-visually using keyboard commands combined with spatialized audio cues \cite{fan2023improving}. While this increased independence, participants reported that overlapping audio streams imposed higher cognitive load, making it difficult to focus on the presenter's message. Other approaches focus on improving the slides themselves. For example, SlideCho enables flexible non-visual exploration of recorded slides, allowing users to navigate slide structure and textual elements through audio feedback \cite{peng2021slidecho}. Say it All supports presenters by analyzing their speech and flagging slides that lack adequate coverage of visual content \cite{peng2021say}. Similarly, work on accessible authoring tools encourages presenters to include alternative text and logical reading orders when preparing slides \cite{elias2018towards, mack2021designing, horstmann2004automated}.  

Recent work has made substantial progress in this area. Zhang et al. \cite{zhang2023accessibleslides} developed and deployed a system enabling blind users to read and author accessible slides through screen reader integration, demonstrating real-world feasibility of slide accessibility tools. However, their approach focuses on asynchronous slide exploration rather than synchronized listening during live presentations. Peng et al.'s "Say it All" system takes a complementary approach by providing feedback to presenters about which slides lack adequate verbal coverage. While effective, this relies on presenter compliance and does not assist audiences in real-time when descriptions are absent.

These efforts broaden accessibility but share important limitations. Systems that require users to navigate slides during the talk shift cognitive load to the audience, and presenter-support systems depend on voluntary compliance. In contrast, our work explores a passive alternative: automatically enriching presentation audio so that BLV users can access slide content without extra interaction or reliance on presenter behavior. Unlike Zhang et al.'s \cite{zhang2023accessibleslides}  asynchronous exploration or Peng et al.'s presenter-focused approach,  our system provides passive, synchronized access to slide content by restructuring the audio stream itself.

\subsection{Video Editing and Audio Description for Accessibility}
Research in video accessibility demonstrates the value of inserting concise narration into constrained timelines. Rescribe automatically generates shortened descriptions and places them in natural pauses, improving comprehension without disrupting pacing~\cite{pavel2020rescribe}. Other systems support description reuse or automatic captioning of images on the web and social media~\cite{gleason2020twitter, guinness2018caption, bigham2006webinsight}. These projects emphasize conciseness, timing, and seamless integration with primary content.

While these techniques target asynchronous or recorded media, they illustrate principles critical to accessibility: narration must be brief, well-placed, and aligned with the flow of the source. Our work applies these principles to live presentations, where timing is constrained and users cannot pause or replay, extending narration strategies to a synchronous setting.

\subsection{Near Real-Time Editing and Temporal Buffering}
Short temporal buffers have long been used to restructure live communication. Broadcasting workflows use a few seconds of delay to censor inappropriate speech, skip filler content, and smooth transitions~\cite{engley2024being}. In accessibility contexts, buffering has been shown to improve caption accuracy and sign language interpretation by providing extra processing time without reducing perceived timeliness \cite{krause2025conceptually, liu2023modeling, kushalnagar2014accessibility, cokely1986effects}. Lasecki \etal demonstrated that slight delays can enhance quality in real-time crowdsourcing by allowing context-aware editing \cite{lasecki2013warping}.

These examples show that even minimal delays can unlock opportunities for restructuring live content. Our work extends this insight to slide presentations by introducing a five-second buffer that trims redundant speech and inserts slide descriptions at transition points, creating opportunities for accessibility that remain closely aligned with real-time delivery.

\subsection{Multimodal Interface Design and Screen Reading}

Our work also draws on principles from multimodal interface design and screen reading research. Oviatt \cite{oviatt2007multimodal} established foundational principles for multimodal fission---the process of distributing information across multiple output modalities. In our system, we apply fission by separating presenter speech (auditory channel) from slide descriptions (synthesized speech in the same auditory channel but temporally separated). This differs from systems that use spatial audio or parallel channels, instead relying on temporal separation within a single audio stream.

Earlier work on accessible interfaces for blind users explored bottom-up approaches to GUI accessibility. Gunzenhäuser and Weber \cite{gunzenhauser1994gui} pioneered frame-buffer monitoring techniques to detect visual changes, a principle we adapt for slide transition detection. More recently, systems like VizLens \cite{guo2016vizlens} demonstrated robust screen reading for real-world interfaces using computer vision. While VizLens focuses on static interface elements, our system extends similar detection principles to dynamic presentation contexts using large-language models.

In educational settings, researchers have explored human-mediated accessibility support. Freire et al. \cite{freire2010whiteboard} investigated synchronous e-learning accessibility through human intermediaries who described whiteboard content to blind students. Their findings highlighted the value of timely descriptions during instruction but also the scalability limitations of human mediation. Our approach automates this mediation role, offering a scalable alternative that maintains the benefits of synchronized access without requiring dedicated human support.

These diverse threads—temporal buffering, multimodal output design, visual change detection, and automated mediation—converge in our design, which combines principles from broadcasting, accessibility research, and HCI to create a novel approach to presentation accessibility.

\section{System Concept and Design Goals}
Our goal is to make slide presentations more accessible to BLV audiences by providing essential slide information within the presentation flow, without requiring presenter compliance or additional user interaction. While our current evaluation focuses on recorded presentations, the system design is informed by principles applicable to future live deployment. To achieve this, we introduce a delay-buffered narration approach that restructures presentation audio by trimming redundancy and inserting short slide descriptions at the moment of slide transitions.

The system operates on a simple principle: introducing a short delay between the original audio and the enriched audio stream creates opportunities for lightweight editing. In our implementation, a five-second buffer is applied to the live speech stream. Within this buffer, the system analyzes the input, removes filler segments, and reallocates the saved time to embed slide descriptions. These descriptions consist of the slide number, title, and a brief characterization of visual content such as images or diagrams. Importantly, descriptions are not inserted arbitrarily but are aligned with slide transitions, ensuring that users receive information at the exact point when the presentation content changes. 

Figure~\ref{fig:concept} illustrates the processing pipeline. The process begins with input capture, where the presenter’s speech and the current slide are recorded or streamed into the system. A buffering module maintains a short temporal delay to allow processing. Next, a redundancy detection module identifies non-essential speech segments—such as fillers ("um," "you know"), self-corrections, or long pauses—and marks them for removal. In parallel, a slide-tracking module monitors slide transitions through screen capture, presentation software integration, or external sensors. When a transition is detected, a description generation module retrieves or synthesizes a concise description of the slide, drawing on metadata such as titles and visual content. Finally, the output synthesis module seamlessly integrates the trimmed speech with the slide description, producing an enriched audio stream delivered to BLV listeners.

This design is guided by three goals. First, it should create opportunities for narration by reclaiming time from redundant segments of speech. Second, it should insert contextual slide descriptions at transitions in a way that supports orientation and comprehension. Third, it should maintain natural pacing so that the enriched stream feels coherent and remains closely aligned with the presenter’s timing.

Unlike prior interactive systems that demand active exploration, our approach deliberately supports \textbf{passive listening}: BLV users can follow the enriched audio stream as they would a normal talk, without needing to manage additional controls or audio channels. This makes the system well-suited to live events, where time is limited and cognitive resources are already taxed.

\subsection{Scope and Evaluation Approach}

While our approach is designed with principles applicable to live presentations, our evaluation focuses on recorded presentation videos. This methodological choice allows us to systematically assess the quality of automated editing outputs, measure user comprehension and orientation improvements, and identify technical challenges under controlled conditions before attempting deployment in live contexts.

Evaluating with recorded videos offers several advantages for this stage of development: (1) it ensures consistent stimuli across participants, enabling rigorous comparison between edited and unedited conditions; (2) it allows detailed analysis of system performance across different presentation styles and content types; (3) it permits iterative refinement of detection and description algorithms without the additional complexity of network latency and real-time constraints; and (4) it provides baseline effectiveness measures that inform requirements for live deployment.

We acknowledge that live presentations introduce additional challenges not captured in our evaluation, such as the effect of the time buffer in the live presentation context. 

Nevertheless, the current evaluation establishes the foundational effectiveness of delay-buffered editing for presentation accessibility and demonstrates that the benefits substantially outweigh the costs when applied to recorded materials.

\section{Exploratory Simulation Study}
Before building an automated prototype, we first conducted an exploratory study to examine the feasibility and effectiveness of the delay-buffered narration concept. The aim was twofold: to test whether redundant segments of speech could be trimmed to create sufficient time for descriptions, and to assess whether brief slide descriptions inserted at transitions improved comprehension for BLV audiences.

\subsection{Method}

\textbf{Participants:} Four BLV individuals (three male, one female; mean age 42, $SD = 14.1$) were recruited from local blindness organizations and university accessibility offices (Table~\ref{tab:study1-participants}). This study was conducted with approval Institutional Review Board (IRB Protocol [2024-055 (N)]). Participants provided informed consent before taking part in the study.

\textbf{Materials:} We selected four recorded educational presentations (3--6 minutes each) covering diverse topics (history, science, technology, health). Videos were chosen to represent different presentation styles: two with slower-paced delivery (120--140 words per minute) and two with faster pacing (160--180 wpm). Each contained 4--7 slides with varying visual complexity (0--3 images per presentation). To simulate delay-buffered editing in a controlled manner, a researcher manually edited the videos to emulate the core mechanisms of the automated system, including the application of a short time buffer and the removal of redundant speech segments.

\textbf{Procedure:} Sessions were conducted remotely via Zoom, lasting approximately 60 minutes. Each participant listened to four presentations in randomized order: two unedited (original audio) and two edited (with redundancy removal and slide descriptions). Presentation-to-condition assignment was counterbalanced across participants (P1–P2 heard Videos 1–2 as unedited and 3–4 as edited; P3–P4 heard the reverse). Participants used their personal computers with headphones and their preferred screen reader for interface navigation.

After each presentation, participants completed a brief comprehension quiz (3-4 questions about slide content) followed by a semi-structured interview lasting 5-8 minutes. Interview questions included:
\begin{itemize}
    \item ``How clear was the presentation content?''
    \item ``Could you tell when slides changed?''
    \item ``How useful were the slide descriptions?'' (edited condition only)
    \item ``Was anything confusing or distracting?''
\end{itemize}

All sessions were audio-recorded with permission and transcribed for analysis. Participants received a \$30/hour gift card for their time.

\begin{table}[!t]
  \centering
  \large
  \begin{tabular}{lccc}
    \toprule
    ID & Age & Current Level of Vision & Gender \\
    \midrule
    P1 & 51 & Totally Blind      & Male   \\
    P2 & 30 & Light Perception   & Male   \\
    P3 & 30 & Legally Blind      & Male   \\
    P4 & 57 & Light Perception   & Female \\
    \bottomrule
  \end{tabular}
  \caption{Demographic and background information for participants in the exploratory simulation study.}
  \label{tab:study1-participants}
\end{table}

\subsection{Findings}
\label{sec:exploratory-findings}

\textbf{Feasibility of narration windows.} Trimming redundant segments consistently created insertion opportunities without lengthening the videos. Table~\ref{tab:timing_comparison} summarizes the comparison of total duration before and after editing, showing that narration could be added without exceeding the original talk length.

\begin{table*}[t]
\centering
\begin{tabular}{@{}llcccc@{}}
\toprule
\textbf{ID} & \textbf{Title} & \textbf{Orig.} & \textbf{After Trim} & \textbf{Final} & $\mathbf{\Delta}$\textbf{Time} \\ \midrule
VID1 & Student Satisfaction Before the Pandemic & 9m 37s & 7m 08s & 7m 18s & $-2$m $19$s \\
VID2 & Trial English Class Demo & 10m 01s & 9m 30s & 9m 42s & $-0$m $59$s \\
VID3 & How Prompt Injection Works in LLM & 10m 05s & 9m 20s & 9m 58s & $-0$m $47$s \\
VID4 & Muscle Relaxants and Pain Meds & 10m 00s & 9m 23s & 9m 57s & $-0$m $43$s \\ \bottomrule
\end{tabular}
\caption{Timing comparison before and after editing presentation videos. `After Trim'' is duration after removing redundant speech. Final'' includes inserted slide descriptions. $\Delta$Time shows the difference from the original.}
\label{tab:timing_comparison}
\end{table*}

\textbf{Improved comprehension and orientation.} Participants reported that edited videos were clearer, easier to follow, and more informative than unedited ones. In particular, slide transitions were much easier to detect: all four participants noted that they could recognize when a slide changed, helping them remain oriented during the talk.

\textbf{Qualitative response patterns.} To systematically analyze participants' interview feedback, we examined patterns in their open-ended responses. Table~\ref{tab:interview_patterns_exploratory} summarizes response patterns across eight dimensions of presentation quality, categorizing each participant's feedback as positive (indicating success or satisfaction), mixed (indicating partial success or ambivalence), or negative (indicating difficulty or dissatisfaction).

\begin{table}[h]
\centering
\small
\begin{tabular}{@{}lcccccc@{}}
    \toprule
    & \multicolumn{3}{c}{\textbf{Original (n=4)}} & \multicolumn{3}{c}{\textbf{Edited (n=4)}} \\
    \cmidrule(lr){2-4} \cmidrule(lr){5-7}
    \textbf{Dimension} & \textbf{Pos} & \textbf{Mix} & \textbf{Neg} & \textbf{Pos} & \textbf{Mix} & \textbf{Neg} \\
    \midrule
    Understand slides & 0 & 1 & 3 & 4 & 0 & 0 \\
    Clear slide changes & 0 & 1 & 3 & 4 & 0 & 0 \\
    Picture slide layout & 0 & 1 & 3 & 4 & 0 & 0 \\
    Descriptions (E only) & --- & --- & --- & 4 & 0 & 0 \\
    Pace appropriate & 1 & 1 & 2 & 3 & 1 & 0 \\
    Info amount & 1 & 1 & 2 & 4 & 0 & 0 \\
    Follow speaker & 1 & 1 & 2 & 3 & 1 & 0 \\
    Helpful for future & --- & --- & --- & 4 & 0 & 0 \\
    \bottomrule
\end{tabular}
\vspace{6pt}
\caption{Distribution of response patterns for interview feedback across eight dimensions. Responses were categorized as Positive, Mixed, or Negative based on participant statements. ``E only'' indicates questions asked only in the edited condition.}
\label{tab:interview_patterns_exploratory}
\end{table}

In the original condition, responses were predominantly negative or mixed across core dimensions (mean 87.5\% negative/mixed). For example, when asked ``Could you understand what each slide was about?'' three participants gave clearly negative responses (``hard to understand,'' ``couldn't understand,'' rated 1/5) and one gave a mixed response (rated 2/5, noting ``Not all but some slides I was able to catch''). Similarly, for ``Was it clear when the speaker moved from one slide to another?'' three participants reported difficulty (``No clear,'' ``Not Clear,'' ``No''), while one provided a qualified response (``Not all but some slides move I was able to catch'').

In contrast, the edited condition elicited uniformly positive responses across all dimensions (mean 93.75\% positive). All four participants (100\%) indicated that they could understand what each slide was about, rating comprehension as 4 or 5 on a 5-point scale and providing affirmative responses. For slide transition clarity, all four participants confirmed transitions were clear (``yes it was clear,'' ``Yes,'' ``yes''). Regarding the quality of slide descriptions themselves, all participants provided positive assessments (``slide description was clear enough,'' ``Yes it was easy to follow,'' ``It was clear and easy to follow,'' ``It was clear enough'').

The most substantial improvements appeared in three areas. First, \textit{understanding what each slide was about} shifted from predominantly negative (3/4 negative, 1/4 mixed) to universally positive (4/4 positive), reflecting the direct impact of added slide descriptions on comprehension. Second, \textit{clarity of slide changes} showed a parallel pattern, with participants moving from confusion about transitions to confident detection. Third, \textit{helpfulness for future presentations} (assessed only in the edited condition) received universal endorsement, with all four participants stating they would want this support (``Yes for sure,'' ``Yes,'' ``YES,'' ``Yes It helps'').

Even dimensions with smaller differences showed consistent improvement. For \textit{pace appropriateness}, the edited condition received three positive and one mixed response, compared to one positive, one mixed, and two negative in the original. Similarly, \textit{ease of following the speaker} improved from one positive, one mixed, and two negative (original) to three positive and one mixed (edited). These patterns suggest that the editing approach successfully enhanced presentation accessibility across multiple experiential dimensions without introducing new complications.

\textbf{Perceived usefulness.} All participants expressed interest in having this type of support available in live presentations or classroom settings. Suggestions included offering slightly more detail for certain visuals and adding short pauses to better separate descriptions from the presenter's speech.

\section{Automated System and Evaluation}
Building on the insights from the exploratory simulation study, we developed an automated system that implements a delay-buffered narration pipeline. The purpose of this study was to evaluate the quality and usefulness of the audios generated by the system, and to identify technical challenges that arise in automated processing. Unlike the exploratory study, where narration was inserted manually, here all redundancy removal and description integration were handled by the system.

We evaluated the automated system with twelve blind and low-vision (BLV) adults (P1--P12) recruited through local blindness organizations and university accessibility offices. Table~\ref{tab:participants} summarizes their age, level of vision, gender, vision duration (Year).

\subsection{Implementation}
The automated pipeline consists of three sequential modules: slide transition detection, slide description generation, and redundancy removal, all operating within a five-second delay buffer.

\textbf{Slide transition and description generation.} Detecting slide changes efficiently is critical for timely narration. The system first computes perceptual hash (pHash) values for consecutive video frames. If the difference between two hashes exceeds a threshold of 3, the candidate frame is flagged for further analysis. This lightweight check reduces latency, since invoking an LLM to process every frame is computationally expensive. For flagged frames, GPT-4o-mini~\cite{hurst2024gpt} is used to extract slide titles, which are then compared; a slide transition is confirmed only if the titles differ.

Once a transition is confirmed, GPT-4o-mini generates the accompanying description. We use the following prompt template:

\textbf{System Prompt:}
\begin{quote}
\textit{``You are generating accessibility descriptions for presentation slides for blind and low-vision audiences. Be concise and informative.''}
\end{quote}

\textbf{User Prompt:}
\begin{quote}
\textit{``Describe this presentation slide in one sentence (maximum 20 words). Include: 1) The slide title or main heading, 2) Key visual elements (charts, images, diagrams). Format: `Slide [number]: [Title]. [Visual description].' Example: `Slide 5: Results. Bar chart comparing three experimental conditions.'\,''}
\end{quote}

We set \texttt{temperature=0.3} for consistency and \texttt{max\_tokens=50} to enforce brevity. The structured prompt ensures descriptions follow a consistent format: slide number, title, and a single sentence describing visual content. This approach is informed by prior work on audio descriptions~\cite{pavel2020rescribe}, 
which emphasizes the importance of concise, well-structured narration.

Example outputs from our system:
\begin{itemize}
    \item ``Slide 2: Introduction. Image of a classroom with students using laptops.''
    \item ``Slide 7: Method. Flowchart showing four-stage research process.''
    \item ``Slide 12: Conclusion. Bullet points summarizing three key findings.''
\end{itemize}

We found that this template produces descriptions averaging 12--15 words, which can be read by text-to-speech (TTS) in 3--5 seconds, fitting comfortably within typical inter-slide pauses.

\textbf{Redundancy removal.} After descriptions are inserted, the system reclaims additional time by shortening the presenter's speech. This step operates in two ways:

\textbf{Silence Detection and Trimming:} Silent segments with energy below $-40$ dB are identified and trimmed. We use the \texttt{pydub} library's silence detection with a minimum silence length of 500ms to avoid removing brief natural pauses. Extended pauses ($>1$ second) are reduced to 300ms to maintain speech rhythm while reclaiming time.

\textbf{Filler Word Detection and Removal:} Filler expressions are detected using a multi-step process. First, we use Whisper (large-v2 model) to generate timestamped transcripts of the presentation audio. We then apply pattern matching to identify common filler expressions using the regular expression:  (um, uh, er, ah, like, you know, I mean, kind of, sort of) (case-insensitive). To avoid false positives (e.g., ``um'' within ``aluminum''), we use word-boundary matching and validate that detected segments align with disfluency patterns in the audio waveform (sudden energy drops or hesitations). Once identified, filler segments are extracted using their timestamps and removed from the audio stream using the \texttt{AudioSegment} class from \texttt{pydub}.

This two-stage redundancy removal — which relies on the Whisper large-v2 automatic speech recognition model ~\cite{radford2023robust} for timestamped transcription — typically reclaims 10–25\% of presentation time, creating sufficient space for slide descriptions without aggressive cutting that might remove meaningful emphasis or prosodic cues.

\textbf{Buffer alignment and synchronization.} A technical challenge arises when aggressive trimming causes the edited audio to overtake the original stream, leaving listeners with silence until the presenter catches up. To avoid this, the system processes the video in five-second chunks and enforces a time-alignment constraint. For each chunk $t$, the system ensures that the cumulative length of the edited audio, plus the buffer, plus the edited length of the current chunk, is never shorter than the elapsed duration of the original talk:

\begin{equation}
B + L_{\text{edited}}^{(t)} + L_{\text{chunk}}^{(t)} \geq L_{\text{orig}}^{(t)}
\end{equation}

where $B$ is the buffer (five seconds), $L_{\text{edited}}^{(t)}$ is the cumulative length of the edited audio up to chunk $t$, $L_{\text{chunk}}^{(t)}$ is the edited duration of the current chunk, and $L_{\text{orig}}^{(t)}$ is the cumulative duration of the original audio up to the end of chunk $t$.

This constraint ensured that the edited output stream never ran ahead of the original, maintaining temporal alignment with the live talk. 

\begin{table}[!t]
  \centering
  \small
  \begin{tabular}{@{}lcccc@{}}
    \toprule
    \textbf{ID} & \textbf{Age} & \textbf{Level of Vision} & \textbf{Gender} & \textbf{Vision duration (Year)} \\
    \midrule
    P1  & 51 & Totally Blind    & Male   & 5  \\
    P2  & 30 & Legally Blind    & Male   & 5  \\
    P3  & 34 & Totally Blind    & Male   & 34 \\
    P4  & 40 & Light Perception & Female & 40 \\
    P5  & 23 & Light Perception & Female & 23 \\
    P6  & 40 & Legally Blind    & Female & 40 \\
    P7  & 36 & Totally Blind    & Female & 16 \\
    P8  & 56 & Legally Blind    & Male   & 7  \\
    P9  & 61 & Legally Blind    & Male   & 6  \\
    P10 & 43 & Totally Blind    & Male   & 14 \\
    P11 & 59 & Totally Blind    & Male   & 17 \\
    P12 & 26 & Totally Blind    & Male   & 26 \\
    \bottomrule
  \end{tabular}
  \caption{Demographic and background information of participants in the automated-system evaluation.}
  \label{tab:participants}
\end{table}

\subsubsection{System Limitations}
\label{subsec:system-limitations}

Our implementation prioritizes presentations with stable slide content. 
Technical constraints emerge under specific conditions, including animations that trigger false detections, embedded videos that overwhelm the frame-difference pipeline, rapid slide skipping without presenter narration, and sensitivity to audio quality and non-English speech. These reflect current implementation choices rather than fundamental barriers; detailed analysis of each limitation, underlying causes, and mitigation strategies is provided in Section~\ref{sec:challenges}.

\begin{table*}[!t]
\centering
\begin{tabular}{@{}llcccccc@{}}
\toprule
\textbf{ID} & \textbf{Presentation Title} & \textbf{Original} & \textbf{Edited Audio} & \textbf{Change} & \textbf{Slides} & \textbf{Images} \\ \midrule
Video 1 & Student Satisfaction Before the Pandemic           & 3m 57s & 3m 57s (+5s TB) & 0m 00s  & 5  & 1 \\
Video 2 & Function of the Nervous System                     & 3m 23s & 3m 42s (+5s TB) & 0m 19s  & 6  & 3 \\
Video 3 & How Prompt Injection Works in LLM                  & 5m 15s & 5m 16s (+5s TB) & 0m 01s  & 4  & 1 \\
Video 4 & Muscle Relaxants and Pain Control                  & 5m 44s & 5m 41s (+5s TB) & -0m 03s & 3  & 0 \\
Video 5 & Breaking AI Defenses in the Quack Level            & 9m 52s & 9m 52s (+5s TB) & 0m 00s  & 6  & 4 \\
Video 6 & Compass Maps Puzzle Challenge                      & 9m 05s & 9m 05s (+5s TB) & 0m 00s  & 11 & 5 \\ \bottomrule
\end{tabular}
\vspace{6pt}
\caption{Comparison of original video durations with final edited audio outputs. \textit{Edited Audio} version was generated by adding audio slide descriptions, removing pauses, and eliminating filler words. \textit{Change} indicates the duration difference between the original video.}
\label{tab:evaluation_video_info}
\end{table*}

\subsection{Materials and Video Selection}

We prepared six recorded educational presentations sourced from publicly available lecture videos on YouTube and academic conference recordings. The videos included raw live presentations without editing to simulate the live presentation context. Videos were selected to stratify across domains, speaking rates, visual complexity, and presenter demographics across multiple dimensions:

\begin{itemize}
    \item \textbf{Domains:} Computer science (2 videos), health sciences (2), social sciences (1), physical sciences (1)
    \item \textbf{Duration:} Ranging from 3:23 to 9:52 minutes (mean = 6:16, SD = 2:45)
    \item \textbf{Speaking rate:} 110--185 words per minute
    \item \textbf{Visual complexity:} 3--11 slides, 0--5 images per video
    \item \textbf{Presenter characteristics:} 4 male, 2 female presenters; mix of native and non-native English speakers
\end{itemize}

Table~\ref{tab:evaluation_video_info}  provides detailed characteristics of each video. This stratified approach reduces confounding due to presentation style and improves generalizability across academic contexts across different presentation styles and content types.

\subsection{Experimental Design}

We employed a within-subjects, content-counterbalanced, randomized
design with two conditions (Original vs.\ Edited Audio) and 12 BLV
participants divided into two counterbalanced groups. Each participant completed six presentation trials: three in the original condition and three in the edited condition.

To counterbalance for video effects, Set 1 (Participants 1-6) experienced Videos 1, 3, and 6 in the original condition and Videos 2, 4, and 5 in the edited condition. Set 2 (Participants 7--12) received the reverse assignment. Within each condition, the presentation order of the three videos was randomized independently for each participant, ensuring that any observed improvements cannot be attributed to learning effects, fatigue, or inherent video differences.

\subsection{Procedure}

Sessions were conducted remotely via Zoom (90–120 minutes). All study procedures were approved by the Institutional Review Board (IRB Protocol [2024-055 (N)]). Participants accessed materials through a secure, screen-reader-compatible web interface. After informed consent and a demographic questionnaire, participants completed six presentation trials using a within-subjects design with counterbalanced presentation order.

For each presentation, participants: (1) listened to audio (3--10 minutes); (2) answered three content-specific comprehension questions; (3) completed a 4-item Likert-scale survey assessing comprehension, audio clarity, cognitive 
load, and ease of following; and (4) participated in a 3--5 minute semi-structured interview. All interviews were audio-recorded and transcribed for analysis. Participants were compensated at \$30/hour and received two 5-minute breaks.

Table~\ref{tab:evaluation_video_info} summarizes presentation durations before and after automated processing, including redundancy removal, inserted slide descriptions, and the five-second delay buffer. The complete semi-structured interview protocol is provided in Appendix~\ref{sec:appendixB}.

\begin{figure*}
    \centering
    \includegraphics[width=\textwidth]{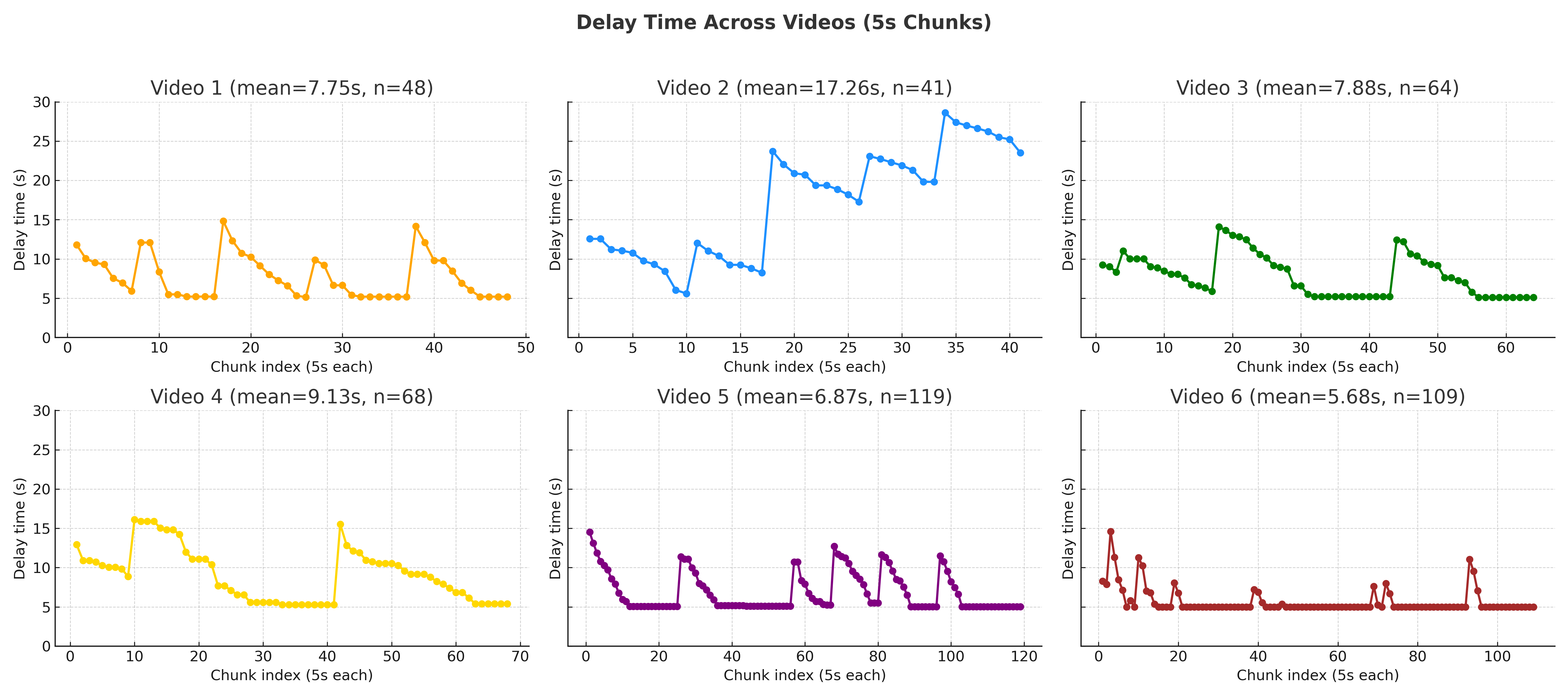}
    \caption{Measured delays across presentation videos under near real-time editing. Overall delays stabilized near the five-second buffer, while sharp peaks correspond to moments when slide descriptions were inserted. Each point represents the measured delay at a single 5-second chunk boundary.}
    \label{fig:delay}
    \Description{}
\end{figure*}

\subsubsection{Qualitative Analysis Procedures}
\label{subsec:qualitative-methods}

Interview data were analyzed using thematic analysis following the six-phase approach described by Braun and Clarke \cite{braun2006using}. The qualitative analysis focused on the 12 open-ended feedback interviews collected after all participants completed both original and edited video conditions.

\textbf{Data Transcription and Preparation.}
All interviews were audio-recorded with participant permission and transcribed verbatim by research team members. Transcripts were subsequently checked against audio recordings to ensure accuracy. Following transcription, responses were compiled into a structured spreadsheet with participant identifiers (P1--P12), question number, response text, and video condition (original vs.\ edited).

\textbf{Codebook Development.}
To develop a systematic and consistent coding scheme, the research team independently reviewed 25\% of the interview data ($n = 3$ feedback interviews; randomly selected from the 12 total interviews) and identified emergent patterns and codes. The team then convened to discuss these initial observations and reconcile perspectives, yielding a preliminary codebook with 18 initial codes organized into five preliminary subcategories. This collaborative approach ensured that the coding scheme captured meaningful dimensions of participant experience while maintaining consistency across the analysis.

\textbf{Full Dataset Coding.}
The remaining 75\% of interviews ($n = 9$ feedback interviews) were coded by the first author using the established 18-code scheme. Throughout the coding process, all assignments were documented in a spreadsheet with columns for participant ID, interview text, assigned codes, and theme categorization. Codes were then reviewed across all 12 interviews and consolidated into three overarching thematic categories through consensus discussion between the first and second authors: (1) \textit{Orientation Through Slide Transitions}—codes related to participants' ability to detect when slides change; (2) \textit{Visual Access and Comprehension}—codes related to understanding slide content and recognizing visual elements; and (3) \textit{Identified Challenges and Refinement Opportunities}—codes related to technical limitations, prosodic issues, and participant-suggested improvements. Themes were generated inductively from the data rather than imposed a priori.

\textbf{Analysis and Representation.}
Representative quotations supporting each theme are presented in Section~\ref{subsec:qualitative-findings}. All quotations are attributed to participant identifiers (P1--P12) and video condition to provide context while maintaining anonymity.

\subsection{Analysis of Delays in Near Real-Time Editing}  

To assess the effect of the near real-time editing on the presentation duration, we measured the cumulative delay between the original presentation audio and the enriched audio output across all videos (Figure~\ref{fig:delay}). Delays arise because the system must allocate time to insert slide descriptions while ensuring that the edited stream does not overtake the original presentation.  

Across most videos, the final delay at the end of the presentation remained close to the target buffer of five seconds ($M=5.14$, $SD=0.15$) except for V2. This indicates that silence reduction and redundancy removal were generally effective in reclaiming sufficient time for narration, keeping the edited output tightly synchronized with the presenter’s pace.  

However, one notable exception occurred in V2, where the cumulative delay increased substantially (23.51 seconds). Analysis revealed that this deviation was caused by the presenter advancing through several slides rapidly without speaking. In such cases, the system generated slide descriptions for each skipped slide, but had limited opportunities to remove silences or redundant speech to compensate. This resulted in accumulated delays beyond the intended buffer.  

These findings suggest that while the near real-time editing approach can maintain stable delays under typical speaking patterns, additional mechanisms are needed to handle edge cases. In particular, the system would benefit from algorithms that detect and suppress descriptions of "meaningless transitions," such as when a presenter skips multiple slides without providing commentary. Addressing this challenge will be important for ensuring consistent synchronization in live deployments.  

\subsection{Measures}
We employed a combination of interview-based qualitative assessment and objective performance measures to assess the impact of the edited audio condition compared to the original recordings.

\subsubsection{Qualitative Measures}

\textbf{Interview Questions and Response Analysis.} Following each presentation, participants responded to open-ended interview questions assessing their subjective experience. Questions were asked in both conditions (original and edited) to enable direct comparison, with additional questions asked exclusively in the edited condition to assess description quality:

\begin{itemize}
    \item \textbf{Common Questions (both conditions):} Asked in both original and edited conditions to assess: comprehension of slide content (Understand Slides), clarity of slide transitions (Clear Slide Changes), presentation pacing (Pace Appropriate), and ease of following the presentation (Ease of Following).
    
    \item \textbf{Edited-Only Questions:} Asked exclusively in the edited condition to assess description quality, including: whether descriptions were clear and easy to follow, whether they helped visualize slide content, whether they were difficult to follow alongside the speaker, and whether participants would want them in future presentations. Full per-question response breakdowns are provided in Appendix~\ref{sec:appendixA}.
\end{itemize}

We note that subjective questions such as "Could you understand what each slide was about?" were designed to capture participants' overall impression of comprehension difficulty rather than detailed recall of every individual slide. These ratings were complemented by objective content-specific questions in Section~\ref{subsubsection:objective-measure} that assessed accuracy of counting slides, recognizing visual elements in the slides, recall of contents, accuracy of counting images, providing a more granular measure of comprehension.

All responses were audio-recorded, transcribed verbatim, and categorized to identify response patterns.

\subsubsection{Objective Measures}
\label{subsubsection:objective-measure}

\textbf{Comprehension Assessment.} Comprehension was measured using researcher-developed binary (yes/no) and short-answer questions tailored to each video's content. Each question was reviewed by two researchers for clarity and relevance before use. The complete set of questions, correct answers, and per-video accuracy breakdowns are provided in Appendix~\ref{sec:appendixB}. Example questions for Video 1 (Student Satisfaction topic):
\begin{itemize}
    \item \textbf{Slide count accuracy:} ``How many slides did the presenter show?'' (Correct answer: 5)
    \item \textbf{Visual recognition:} ``Were there any graphs or charts in the presentation? If yes, describe one.'' (Correct: Yes, one bar chart showing satisfaction scores)
    \item \textbf{Content correctness:} ``What was the main finding about student satisfaction before the pandemic?'' (Correct: 78\% satisfaction rate)
    \item \textbf{Image count accuracy:} ``How many images were shown in the presentation?'' (Correct answer: 1)
\end{itemize}

For each question, we counted the number of correct responses across all participant–video pairs (36 pairs per measure). We then compared the proportion of correct responses between the original and edited audio conditions.

Together, the qualitative response patterns and objective performance measures provide a holistic evaluation, linking participants' subjective experience to their demonstrated comprehension and orientation.

\begin{table*}[!t]
\centering
\caption{Summary of Statistical Tests for Subjective Ratings (Formative study, n=12)}
\label{tab:subjective_ratings}
\begin{tabular}{lcccccc}
\toprule
\textbf{Measure} & \textbf{Original} & \textbf{Edited} & \textbf{Test} &
\textbf{Statistic} & \textbf{p-value} & \textbf{Effect Size} \\
 & \textbf{M (SD)} & \textbf{M (SD)} & & & & \\
\midrule
Understand Slides & 3.42 (1.20) & 1.89 (0.89) & Wilcoxon & $Z = -4.78$ &
$< 0.001$ & $r = 0.69$ (large) \\
Clear Slide Changes                 & 2.89 (1.08) & 2.31 (0.95) & Wilcoxon & $Z = -2.43$ &
$0.015$ & $r = 0.35$ (medium) \\
Pace Appropriate          & 2.67 (0.88) & 2.44 (0.82) & Wilcoxon & $Z = -1.21$ &
$0.23$ & $r = 0.17$ (ns) \\
Ease of following       & 3.19 (1.05) & 2.03 (0.76) & Wilcoxon & $Z = -4.02$ &
$< 0.001$ & $r = 0.58$ (large) \\
\midrule
\multicolumn{7}{l}{\textit{Edited condition only:}} \\
Description clarity     & --- & 2.11 (0.72) & --- & --- & --- & --- \\
Description usefulness  & --- & 1.83 (0.69) & --- & --- & --- & --- \\
\bottomrule
\end{tabular}

\vspace{0.1cm}
\small \textit{Note:} Lower scores indicate better outcomes for all measures.
Wilcoxon signed-rank tests used due to ordinal data and non-normal distributions.
Effect sizes calculated as $r = Z / \sqrt{N}$. ns = not significant.
\end{table*}

\begin{figure*}[!t]
  \centering
  \includegraphics[width=\linewidth]{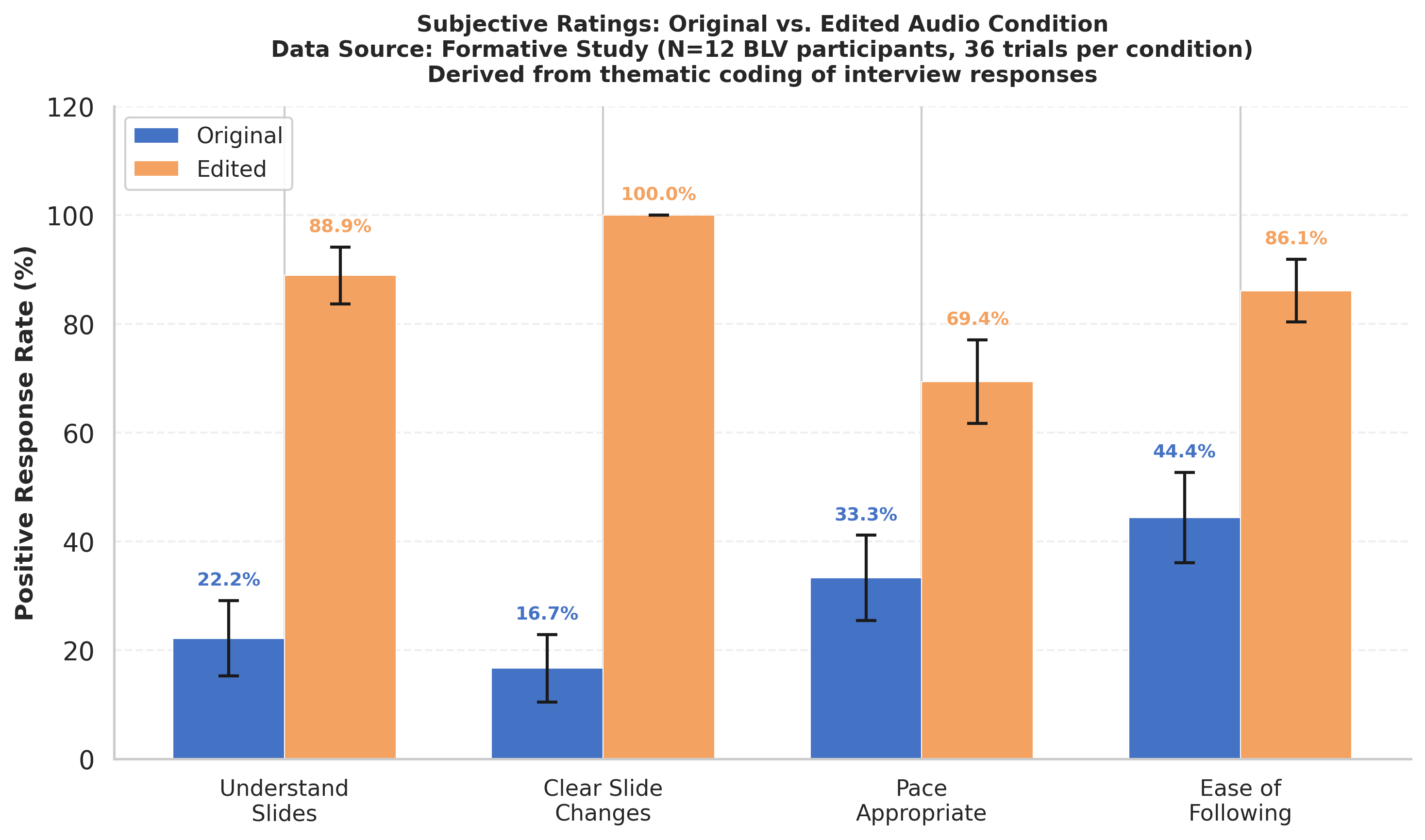}
  \caption{Subjective ratings: percentage of trials receiving positive responses in original vs. edited conditions across four interview dimensions. Error bars represent ±1 standard deviation (SD), computed as the standard deviation of the binomial proportion across 36 trials.}
  \label{fig:subjective-rating}
\end{figure*}

\begin{table*}[!t]
\centering
\begin{tabular}{@{}lcc@{}}
\toprule
\textbf{Metric} & \textbf{Original} & \textbf{Edited Audio} \\
\midrule
Total Participants                          & 12                    & 12                    \\
Total Trials (Participants $\times$ Videos)\textsuperscript{*} & 36 & 36 \\
Comprehension (Mean 1--5)\textsuperscript{\dag} & 3.42               & 4.11                  \\
Slide Transition Awareness (Yes)            & 16.7\% (6/36)         & 100.0\% (36/36)       \\
Image Count Accuracy                        & 27.8\% (10/36)        & 66.7\% (24/36)        \\
Slide Count Accuracy                        & 8.3\% (3/36)          & 80.6\% (29/36)        \\
Visual Recognition            & 41.7\% (15/36)        & 91.7\% (33/36)        \\
Content Correctness (All Videos)      & 50.0\% (54/108)       & 88.9\% (96/108)       \\
\bottomrule
\end{tabular}
\caption{Quantitative comparison across conditions. \textsuperscript{*}Trials reflect rows per condition in the updated dataset (12 participants $\times$ 3 presentations each; 72 combined across both conditions). \textsuperscript{\dag}Edited comprehension values were rescaled (1$\leftrightarrow$5) so higher is better in both columns.}
\label{tab:quant_summary}
\end{table*}

\begin{figure*}[!t]
  \centering
  \includegraphics[width=\linewidth]{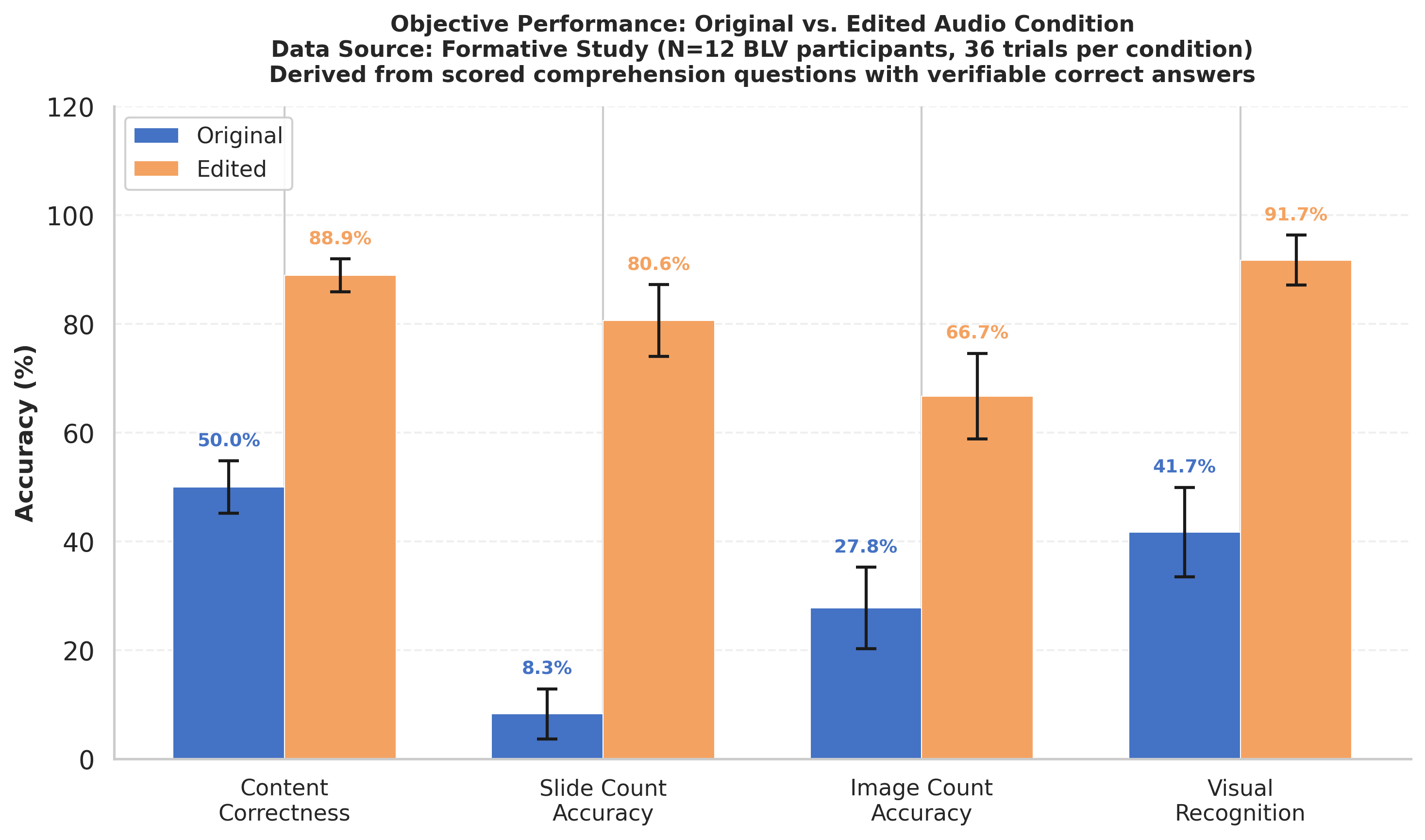}
  \caption{Objective performance: accuracy percentages for original vs. edited conditions. Error bars represent ±1 standard deviation (SD), computed as the standard deviation of the binomial proportion across trials.}
  \label{fig:objective-rating}
\end{figure*}

\section{Results}
We report results by integrating subjective ratings, objective performance, and participant feedback. The findings highlight improvements in comprehension and orientation, changes in clarity and cognitive effort, perceived usefulness, and accuracy of technical cues. Table~\ref{tab:quant_summary} shows the summary of quantitative results.

\begin{table*}[!t]
\centering
\caption{Objective Comprehension Performance by Question Type (Formative study, n=12)}
\label{tab:comprehension8}
\begin{tabular}{lccccc}
\toprule
\textbf{Question Type} & \textbf{Original} & \textbf{Edited} & \textbf{Test} & \textbf{p-value} & \textbf{Effect} \\
 & \textbf{(\% correct)} & \textbf{(\% correct)} & & & \textbf{Size} \\
\midrule
Slide Count Accuracy    & 8.3\%  & 80.6\%  & McNemar      & $0.002$  & ---          \\
Visual recognition & 41.7\% & 91.7\%  & McNemar      & $0.014$  & ---          \\
Content Correctness    & 50.0\% & 88.9\%  & paired t-test & $0.009$ & $d = 0.90$   \\
Image Count Accuracy    & 27.8\%  & 66.7\%  & McNemar      & $0.012$  & ---          \\
\midrule
\textbf{Overall accuracy} & \textbf{50.0\%} & \textbf{88.9\%} & \textbf{paired t-test} & \textbf{$< 0.001$} & \textbf{$d = 2.44$} \\
\bottomrule
\end{tabular}

\vspace{0.1cm}
\small \textit{Note:} McNemar test used for binary outcomes (correct/incorrect on single questions). Paired t-test used for continuous accuracy percentages. All tests two-tailed, $\alpha = 0.05$.
\end{table*}

\subsection{Comprehension and Orientation}

\textbf{Subjective comprehension patterns.} When asked ``Could you understand what each slide was about?'' participants' responses revealed stark differences between conditions. Response classifications (positive, mixed, or negative) were determined through thematic coding of participants qualitative statements accompanying each numerical rating, rather than from rating values alone, as some participants' verbal elaborations diverged from their numerical scores. In the original condition, the majority of responses were negative or mixed (28/36 trials, 77.8\%), with participants describing presentations as ``hard to understand,'' ``I could not understand,'' ``confusing,'' or ``not clear.'' Only eight trials (22.2\%) received positive responses. In contrast, the edited condition elicited predominantly positive responses (32/36 trials, 88.9\%), with participants providing high comprehension ratings (typically 4 or 5 on a 5-point scale when asked) or affirmative statements. Only four trials (11.1\%) received mixed responses, typically from participants noting confusion due to unfamiliar technical content rather than lack of slide descriptions. Table~\ref{tab:subjective_ratings} shows the statistical analysis of participants' subjective ratings.

Representative quotes illustrate this pattern. In the original condition, participants stated: ``I could not understand'' (P3, Video 1), ``Video was confusing without audio description'' (P11, Video 1), and ``Speaker was confusing'' (P4, Videos 1 and 3). In the edited condition, participants instead reported: ``I just able to know what's going on and understand the slide'' (P12, Video 3), ``Audio description really help me to understand the slide content'' (P11, Video 5), and ``It help me to imagine the slide and understand the slide content'' (P2, feedback).

\textbf{Objective comprehension measures.} Accuracy on comprehension questions improved substantially with edited audio. Participants correctly answered an average of 50.0\% (SD = 18.3) of questions in the original condition compared to 88.9\% (SD = 11.2) in the edited condition. A paired $t$-test showed this difference was statistically significant ($t$(11) = 8.45, $p$ < 0.001). All 12 participants showed improvement in the edited condition, with individual gains ranging from 22\% to 67\%. The comparison of participants' response accuracy across question types is presented in Table~\ref{tab:comprehension8}.

These results demonstrate that slide descriptions provided substantial and statistically robust benefits for both subjective comprehension experience and objective performance.

The distribution of interview ratings revealed a substantial shift toward higher satisfaction in the edited condition. In the original condition, participants' mean ratings across the seven common dimensions ranged from 1.5 to 3.5, reflecting mixed and often neutral responses. In contrast, the edited condition consistently yielded higher ratings across all dimensions, with mean ratings ranging from 3.8 to 5, indicating strong positive feedback. This consistent elevation across all questions, including clear slide changes, understand slides, pace appropriate, visual recognition, content correctness, image count accuracy, and slide count accuracy for future use—demonstrates that audio descriptions fundamentally improved participants' subjective experience of the presentations. Figure ~\ref{fig:subjective-rating} and \ref{fig:objective-rating} visualize this uniform improvement across subjective and objective measures, respectively, underscoring the broad benefit of adding structured slide descriptions across multiple aspects of presentation comprehension.

\begin{figure*}[!t]
  \centering
  \includegraphics[width=\linewidth]{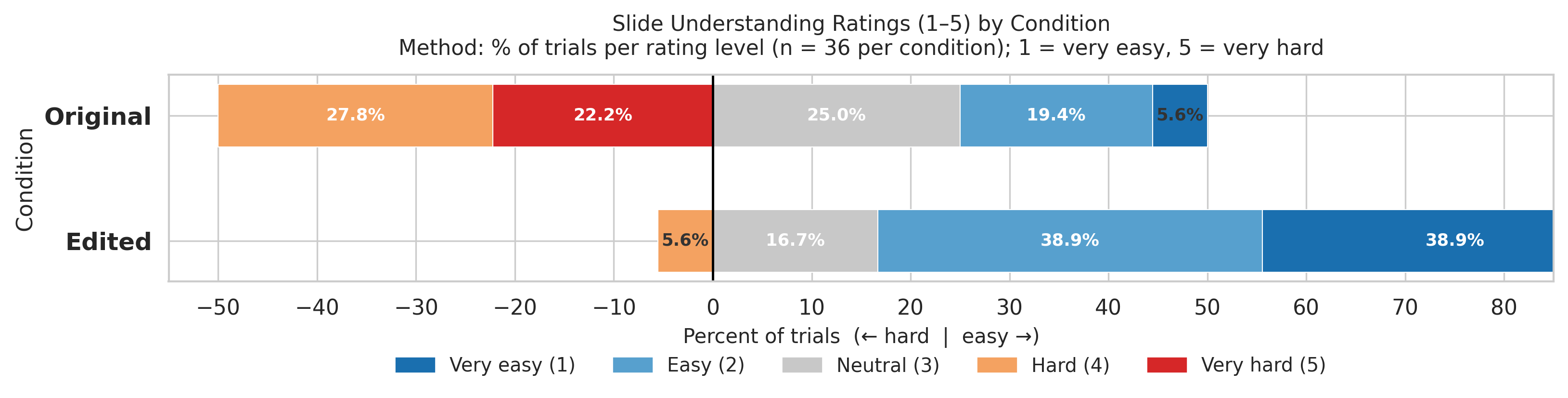}
  \caption{Distribution of 1--5 ratings for
  ``Could you understand what each slide was about?'' for the original and
  edited audio conditions. Bars show the percentage of trials at each rating
  level (1~{=} very easy, 5~{=} very hard), with ratings of 1--2 plotted on
  the positive side and 4--5 on the negative side.}
  \label{fig:slide-understanding-diverging}
\end{figure*}

\subsection{Clarity, Pacing, and Ease of Following}

\textbf{Clarity of slide transitions.} When asked ``Was it clear when the speaker moved from one slide to another?'' the pattern was unambiguous. In the original condition, only 6 of 36 trials (16.7\%) received positive responses (``Yes''), while 30 trials (83.4\%) received negative responses (``No,'' ``No clear,'' ``it was hard to understand''). In the edited condition, all 36 trials (100\%) received positive responses (``Yes,'' ``yes it was clear''), representing a complete reversal. This finding directly supports the quantitative metric: slide transition awareness improved from 16.7\% accuracy (6/36 trials) in the original condition to 100\% (36/36 trials) in the edited condition.

\textbf{Pacing.} Responses to ``Did any part feel too fast, too slow, or confusing?'' revealed nuanced patterns. In the original condition, 24 of 36 trials (66.7\%) mentioned pacing or confusion issues (``it was slow and little bit confusing,'' ``video was fast,'' ``I could not understand''), while 12 trials (33.3\%) reported no issues (``not at all''). In the edited condition, the pattern improved: 25 trials (69.4\%) reported no issues (``not at all,'' ``Not at all''), while 11 trials (30.6\%) mentioned minor concerns, typically related to description speed in technical presentations (``video was little bit fast and slide description was fast as well,'' ``Slide description was fast because slide topic was complex'').

Importantly, participants distinguished between \textit{presentation content difficulty} (domain-specific) and \textit{audio format difficulty} (system-related). For example, P10 noted: ``Video was little bit confusing because I am not familiar with the medical topic'' (edited condition), attributing confusion to domain knowledge rather than description quality.

\textbf{Ease of following.} When asked ``Did you feel there was too much information or anything that made you feel confused or distracted?'' the original condition elicited predominantly negative responses (20/36 trials, 55.6\% mentioned confusion or distraction), with representative quotes including ``Speaker was confusing'' (P4), ``video was confusing'' (P9, P11), and ``it was too much information that makes confused'' (P1). In the edited condition, responses were predominantly positive (31/36 trials, 86.1\% reported no issues: ``not at all,'' ``No''), with only 5 trials (13.9\%) mentioning confusion, typically attributing it to unfamiliar technical content (``I was confused and distracted because of unfamiliar terminology,'' P5) or speaker voice quality rather than description quality.

\subsection{User Experience}
\label{subsec:qualitative-findings}

Following both conditions, participants engaged in semi-structured interviews to explore their experiences. Analysis revealed three consistent themes that converge with objective and subjective metrics.

\textbf{Orientation Through Slide Transitions.} All twelve participants (100\%) emphasized that audio descriptions provided essential cues for slide transitions. Without descriptions, 10/12 participants (83.3\%) explicitly stated that determining when slides changed was ``hard,'' ``confusing,'' or ``impossible.'' Representative feedback: \textit{``I don't know when the next slide is going to start''} and \textit{``I easily get lost''} (P7, P8). This qualitative finding aligns precisely with objective metrics: slide count accuracy improved from 16.7\% accuracy (6/36 trials) to 100.0\% accuracy (36/36 trials).

\textbf{Visual Access and Comprehension.} Nine participants (75\%) reported that descriptions enabled mental visualization of slides. One participant noted: \textit{``I could imagine what was on the screen. The descriptions gave me enough detail to picture the slides''} (P3). Another stated: `\textit{`Audio description really helps me understand the slide content and imagine the slide content as well''} (P11). This qualitative improvement corresponds with objective gains: visual recognition improved from 41.7\% (15/36) to 91.7\% (33/36), and content correctness improved from 50.0\% (54/108 questions) to 88.9\% (96/108 questions).

\textbf{Identified Challenges.} While feedback was overwhelmingly positive, participants identified three 
refinement areas. First, 4/12 participants (33.33\%) noted descriptions felt rushed in technical presentations, 
requesting slower pacing. P5 stated: \textit{``I thought the audio descriptions themselves were 
too fast... I couldn't quite imagine or picture what a slide looked like or what it contained in my head because 
it did not have enough information in my opinion''} (P5). Second, 2/12 participants (16.7\%) 
reported difficulty with information density in dense or specialized domains. P10 noted: 
\textit{``Video was little bit confusing because I am not familiar with the medical topic''} (P10), 
highlighting that domain expertise influences comprehension independent of audio editing quality. Third, 1/12 
participants (8.3\%) experienced moments when aggressive silence removal caused auditory discontinuity, with 
descriptions beginning abruptly after trimmed presenter speech. P8 noted: \textit{``Sometimes the speaker 
being cut off at audio description''} (P8). Despite these challenges, all participants noted that 
descriptions meaningfully improved orientation and comprehension. Suggested refinements included slower text-to-speech (TTS) pacing 
(4 participants), more granular descriptions for technical content (2 participants), and brief audio cues to signal 
transitions between speaker and description (2 participants). These findings point to opportunities for customization 
and prosodic refinement in future iterations.

\textbf{Description quality (edited condition only).} When asked ``Were the slide descriptions clear and easy to follow?'' all 36 trials (100\%) received affirmative responses. Participants consistently used language indicating clarity: ``Yes,'' ``YES,'' ``Yes it was clear and easy to follow,'' ``it was clear and easy to follow,'' ``slide description was clear enough,'' and ``It was clear enough.'' No participant reported difficulty understanding the descriptions themselves, though some noted challenges with pacing (discussed above).

When asked ``Do you think the audio slide descriptions provided enough information to imagine or visualize the slide?'' responses were predominantly positive. Of 36 trials, 31 (86.1\%) received clear affirmative responses (``Yes''), 3 (8.3\%) received qualified responses (``No'' coupled with explanations that more detail would help, e.g., P5: ``I would prefer more information in the description''), and 2 (5.6\%) received negative responses from one participant (P6) who noted that descriptions were ``too fast'' for visualization despite being clear.

\textbf{Future use preference.} When asked ``Do you think this type of description would help you in future presentations or classes?'' all 36 trials (100\%) received unequivocal affirmative responses. Participants stated: ``Yes for sure'' (P2), ``Yes'' (27 instances), ``YES'' (P1, P3), and ``Yes It helps'' (P4). This unanimous endorsement underscores strong perceived utility for real-world deployment.

\textbf{Refinement suggestions.} While feedback was overwhelmingly positive, participants identified specific areas for improvement. Four participants (33.3\%, P4, P5, P6, P12) requested slower description pacing or more detail for complex visuals. Three participants (25\%, P1, P3, P4) suggested adding brief pauses before descriptions to create clearer auditory separation from presenter speech. One participant (P12) requested user control over text-to-speech (TTS) voice and speed.

To further quantify participants’ perceptions, we analyzed responses to questions asked only in the edited condition. Results showed that slide descriptions were rated clear and easy to follow in 100\% (36/36) of edited audios, and they helped participants visualize slide content in 86.1\% (31/36) of cases. Only 11.1\% (4/36) of trials were reported as difficult to follow due to overlap between narration and presenter speech.  

\section{Discussion}
\label{sec:discussion}
This section reflects on the implications of our findings for the design of accessible presentation media. We uncover design tradeoffs around timing, pacing, and auditory integration, as well as practical challenges for real-world deployment. We discuss how these insights inform the design of accessible systems, extend to other modalities, and highlight social and technical considerations.

\subsection{Design Implications}
The findings have several implications for accessible system design. First, the results confirm that small temporal delays can create meaningful opportunities for accessibility without extending presentation length. For example, a conferencing platform such as Zoom could implement a 5-second delay toggle for BLV attendees, transparently buffering audio while the system detects slide transitions and inserts descriptions—similar to how live captioning currently introduces brief delays.Second, there is a trade-off between immediacy and enriched comprehension: while participants valued the clarity of added descriptions, minimizing delay will be critical for adoption in real-time contexts. Third, customization emerged as a recurring theme. Participants differed in their preferences for level of detail and pacing, suggesting that allowing BLV users to adjust narration granularity and timing could better match individual needs. Concretely, a settings panel could offer a verbosity slider (brief: slide title only; standard: title + one-sentence visual description; detailed: title + multi-sentence description with data values), a text-to-speech (TTS) speed control (0.75×–1.5×), and a toggle for redundancy removal aggressiveness (conservative: fillers only; moderate: fillers + long pauses; aggressive: fillers + pauses + repetitions). 

Beyond slide presentations, the same design principles could extend to classrooms, online meetings, livestreams, and even video-based learning platforms. Integration into existing tools such as PowerPoint, Zoom, or Teams could facilitate adoption at scale. More broadly, our automated system demonstrates that delay-buffered approaches offer a middle ground between purely real-time systems (which risk missing opportunities for accessibility) and post-hoc captioning or transcription (which arrive too late to support participation).

Our findings also point to the importance of considering general cognitive load, not merely audio channel capacity. While our system treats silence and redundancy as opportunities for inserting accessibility information, some participants reported that aggressive silence removal occasionally made the audio feel too dense. This suggests that not all silence is expendable: pauses serve cognitive functions beyond simply filling time—they allow listeners to process, integrate, and mentally organize information. Removing too many pauses risks replacing one accessibility barrier (missing visual information) with another (cognitive overload from overly dense audio). Future systems should therefore distinguish between removable redundancy (filler words, hesitations, unintentional repetitions) and functional silence (rhetorical pauses, processing time, emphasis). A more conservative trimming strategy that preserves some natural pacing may be more effective than maximizing the time available for descriptions. This aligns with broader cognitive load theory, which suggests that information density has diminishing returns beyond a point where the learner's processing capacity is exceeded.

\subsection{Technical Challenges and Opportunities}
\label{sec:challenges}
Developing our system revealed several technical challenges that highlight both the promise and the limitations of delay-buffered accessibility systems. A primary difficulty was redundancy removal. While detecting filler words and repeated segments improved clarity, overly aggressive trimming occasionally eliminated meaningful emphasis or subtle cues from the presenter. Achieving a balance between conciseness and preserving speaker intent remains an open challenge. Similarly, slide detection and summarization were generally effective, but dynamic slides (such as animations or incremental builds) introduced inconsistencies, requiring more advanced detection strategies. Another challenge concerned rapid slide skipping, where the system produced unnecessary descriptions with little opportunity to reclaim time, pointing to the need for heuristics that suppress "meaningless transitions." A concrete mitigation strategy would involve a skip-detection heuristic: if more than two slides advance within a single buffer window (5 seconds) without presenter narration, the system could consolidate descriptions into a single summary (e.g., "Slides 4 through 7 were skipped") rather than generating individual descriptions for each, thereby preventing delay accumulation while still keeping users informed of presentation progress.  

Some challenges arose due to descriptions transitioning directly from trimmed presenter speech to text-to-speech (TTS) narration without acoustic separation. P5 reported that \textit{``sometimes I couldn't tell if it was still the speaker or the description starting.''} Adding brief audio cues (0.3-0.5 second earcons or tones) before descriptions could signal the modality shift.A consistent, short cue—such as a two-tone chime—paired with a clearly distinct TTS voice (e.g., differing in pitch, gender, or accent from the presenter) would create a reliable multimodal boundary between presenter speech and system narration, reducing confusion for listeners. In addition, a standard text-to-speech (TTS) voice (Microsoft Azure Neural text-to-speech (TTS), female voice) used for all descriptions caused confusion due to its similarity to the presenter's voice in some cases. When the presenter was also female with a similar pitch (V1, V4, V6), participants reported more difficulty distinguishing narration from presenter speech. Future versions should allow users to select a text-to-speech (TTS) voice that contrasts with the presenter's voice characteristics.

An additional practical consideration is the processing latency introduced by LLM-based components. In our pipeline, GPT-4o-mini is used for both slide title extraction and description generation, and Whisper is used for transcription-based filler detection. In a real-time deployment, these operations would introduce non-trivial latency: LLM inference for description generation typically requires 0.5–2 seconds depending on model load and API response time, and redundancy detection through transcription requires that a complete utterance be available before its redundancy can be assessed. These processing delays would effectively increase the minimum viable buffer time beyond the five seconds allocated for temporal editing alone. For our recorded-video evaluation, processing was performed offline so latency did not affect the user experience. However, in a live deployment scenario, the total system latency—including frame capture, LLM inference, text-to-speech (TTS) synthesis, and audio assembly—would need to fit within the buffer window. Future implementations could mitigate this through on-device models, speculative pre-generation of descriptions triggered by early slide-change signals, or pipeline parallelization. The cost of API-based LLM processing (approximately \$0.01–0.03 per presentation in our evaluation using GPT-4o-mini) is currently modest, but deployments at scale would benefit from lightweight local alternatives to ensure reproducibility and cost-effectiveness.

Aggressive silence removal occasionally eliminated emphatic pauses that carried meaning. P8 noted one instance where \textit{``the speaker paused for emphasis, but in the edited version it just rushed past that point.''} Distinguishing between filler pauses (candidates for removal) and rhetorical pauses (should be preserved) requires prosodic analysis beyond simple silence detection.

Finally, although the five-second buffer provided sufficient time for editing and insertion of descriptions, participants suggested that reducing the buffer would make the system feel more seamless in real-time contexts. Future work could explore adaptive buffering that dynamically adjusts based on presentation pace and system confidence.  

\subsection{Generalization to Other Modalities}
Although our system focused on slide-based presentations, the principles of delay-buffered narration may extend to other forms of visual communication. For instance, live coding demonstrations, interactive whiteboards, or complex data visualizations often pose accessibility barriers for BLV audiences. Applying near real-time editing to these modalities could help identify insertion points for descriptions or commentary, broadening the applicability of delay-buffered approaches beyond static slides.  

\subsection{Social and Educational Impacts}
Our findings also point to broader social and educational implications. By enabling BLV participants to follow presentations more independently, our system reduces reliance on sighted assistance and promotes equitable participation in classrooms, conferences, and professional settings. This shift toward autonomy can foster inclusion, build confidence, and open new opportunities for engagement. In educational contexts in particular, delay-buffered narration has the potential to make lecture materials more accessible in real time, complementing existing accommodations such as note-taking support or post-hoc transcripts. 

We also acknowledge that our system's design is inherently "visual first" in that it operates entirely on the audience side without providing feedback to the presenter. While this design choice enables passive, non-disruptive accessibility support, it carries an unintended consequence: by fully automating accessibility, the system could reduce presenters' motivation to learn and adopt inclusive presentation practices. If presenters are unaware that their talk is being automatically adapted for BLV audiences, they may never develop the awareness or skills needed to create inherently accessible presentations. Future iterations could address this by incorporating presenter-facing feedback—for example, providing post-presentation reports on how many descriptions were inserted, which slides lacked adequate verbal coverage, or how much redundancy was trimmed. Such feedback could serve a dual purpose: improving the automated system's performance while also nudging presenters toward more inclusive communication practices. We view automated accessibility support and presenter education as complementary rather than competing strategies.

\subsection{Limitations}

Our evaluation has several important limitations that should be considered when interpreting findings and planning future work. While our system effectively handles static slide presentations with standard 
speaking patterns, several technical limitations emerge under specific conditions. Animations and incremental builds can trigger multiple false detections because our perceptual hashing threshold (pHash = 3) was optimized 
for static transitions. Embedded videos may overwhelm the detection pipeline due to continuous frame differences. Additionally, rapid slide skipping without 
presenter narration causes delay accumulation beyond the target buffer. Generic or missing slide titles (8\% of our test set) produce uninformative descriptions. When a slide title is absent or uninformative (e.g., "Slide 3" or "Continued"), the system should fall back to describing the dominant visual elements—for example, "Slide 3: A bar chart comparing three conditions" rather than "Slide 3: Continued." This fallback strategy was not fully implemented in our current pipeline but represents a straightforward extension using the same LLM-based description generation with an adjusted prompt that prioritizes visual content over title text.

Beyond these technical constraints, our evaluation was conducted using recorded videos of raw live presentations rather than fully live deployments. This methodological choice ensured experimental control and consistent stimuli across participants but does not capture the full complexity of real-time presentation settings. In particular, although the videos reflect authentic live presentation dynamics, this setup does not allow us to examine how users perceive and adapt to the imposed time buffer during actual live use. Evaluating the system in fully live contexts remains an important direction for future work.

Additionally, our evaluation compared only two conditions: original and fully edited (with both redundancy removal and inserted descriptions). This design does not allow us to disentangle the individual contributions of redundancy trimming and slide descriptions. It is possible that much of the observed improvement is attributable to the presence of any descriptions, regardless of the trimming strategy. Future work should include ablation conditions—such as descriptions inserted only during natural pauses without trimming, or trimming alone without descriptions—to isolate the specific value of each component and better characterize the contribution of the delay-buffered editing strategy as a whole.

\section{Future Work}
\label{sec:future}
Building on our findings, we outline directions for extending delay-buffered editing beyond recorded videos toward live and real-world use. While recorded presentations provide a controlled setting to study temporal accessibility strategies, future work must address technical and interaction challenges related to synchronization, deployment, and personalization.

\subsection{Path Toward Live Deployment}
Our evaluation of recorded presentations establishes the feasibility and effectiveness of delay‑buffered editing, but several research and engineering challenges must be addressed before the system can operate in fully live contexts. On the technical side, future work should develop a real-time streaming architecture that captures live video, performs frame-by-frame slide detection, and manipulates audio within the five-second buffer window. This requires optimizing our current algorithms (for example, our pHash-based detection currently operates at roughly 50--100\,ms per frame) and introducing more robust error handling to cope with noisy or unstable streams. It will also be important to investigate adaptive buffer management strategies that adjust delay length in response to presentation characteristics, such as using shorter buffers for fast-paced talks and longer buffers for dense, visually complex content. Participants' comments suggest that delays in the 3--7 second range may be acceptable, but these boundaries need to be tested empirically in live settings. Beyond buffering, improving slide transition detection for animations, incremental builds, and embedded video will be crucial, potentially through machine-learning methods trained on large corpora of presentation videos. Finally, integrating real-time speech recognition with vision models could enable context-aware description prompts—for instance, generating more detailed chart descriptions when the presenter references "this figure" or "this slide" in their narration.

\subsection{Mitigating the Dual-Timeline Problem}

The five-second buffer introduces a temporal offset between BLV and sighted attendees, raising questions about how to support synchronous participation. Future work should explore interface and interaction techniques that allow users to flexibly move between delayed and real-time experiences, such as an optional "live mode" that temporarily suspends descriptions during time-sensitive segments like Q\&A. Another promising direction is "smart catch-up" strategies that exploit natural pauses between sections to play buffered audio slightly faster (for example, at 1.2–1.5$\times$ speed) until the delay is reduced without compromising comprehension. Research is also needed on presenter-facing interventions: explicitly signaling the presence and magnitude of the delay may encourage speakers to pause briefly before soliciting questions or to structure transitions in ways that are more accommodating to BLV audiences.

\subsection{Personalization and Control}

Real-world deployments will also require greater personalization than the current prototype affords. Future versions of delay‑buffered editing should allow users to adjust buffer length within a reasonable range (for instance, between three and ten seconds), select preferred levels of description verbosity, and configure text-to-speech (TTS) voice and speaking rate. Some participants expressed interest in selectively enabling features—such as using redundancy removal alone, descriptions alone, or both—depending on context. Our present one-size-fits-all configuration serves as a proof of concept, but accessibility tools ultimately need to accommodate diverse preferences, attentional capacities, and situational demands.

\section{Conclusion}

We presented a delay-buffered approach that enhances the accessibility of slide presentations for blind and low-vision audiences by automatically trimming redundant speech and inserting concise slide descriptions at transition points. Through two studies with 16 BLV participants, we demonstrated that this approach substantially improves comprehension, orientation, and awareness of visual content in recorded presentations. Comprehension accuracy increased from 50\% to 89\%, and slide transition detection improved from 16.7\% to 100\%.

While our evaluation focused on recorded presentations to establish feasibility and effectiveness under controlled conditions, the findings provide strong evidence that delay-buffered editing offers a promising path toward more accessible live presentations. The principles of temporal negotiation, redundancy reclamation, and structured narration demonstrated here lay groundwork for future real-time systems that balance the competing demands of immediacy and rich access.

Delay‑buffered editing represents a shift from requiring presenters or audiences to adapt their behavior toward automated, passive accessibility support that enriches the listening experience without imposing extra cognitive or interaction burdens. As presentation-heavy contexts---classrooms, conferences, webinars---increasingly dominate professional and educational life, ensuring equitable access for blind and low-vision participants becomes not just a technical challenge but a social imperative. This work takes a step toward that goal.

\begin{acks}
The authors used LLM to improve the clarity and readability of author-written text. All content was originally written by the authors, who take full responsibility for verifying and approving the final manuscript.
\end{acks}

\bibliographystyle{ACM-Reference-Format}
\bibliography{references}

\appendix
\appendix

\section{APPENDIX A: Survey Instrument}
\label{sec:appendixA}

\subsection*{A.1 Subjective Measures}
\subsubsection*{Original Condition}

For presentations in the original condition, participants rated:

\subsubsection*{1. Comprehension Understanding}
\textbf{Question:} ``Could you understand what each slide was about?''

\begin{description}
    \item[1 =] Very easy to understand
    \item[2 =] Easy to understand
    \item[3 =] Natural
    \item[4 =] Hard to follow
    \item[5 =] Very hard to understand
\end{description}

\subsection*{A.2 Subjective Measures}
\subsubsection*{Edited Condition}

For presentations in the edited audio condition, participants rated:

\subsubsection*{1. Comprehension Understanding}
\textbf{Question:} ``Could you understand what each slide was about?''

\begin{description}
   \item[1 =] Very easy to understand
    \item[2 =] Easy to understand
    \item[3 =] Natural
    \item[4 =] Hard to follow
    \item[5 =] Very hard to understand
\end{description}

\subsubsection*{2. Audio Description Help}
\textbf{Question:} ``Did the audio descriptions help you understand what was on the slide?''

\begin{description}
    \item[1 =] Yes, helped greatly
    \item[2 =] Helped somewhat
    \item[3 =] Neutral
    \item[4 =] Did not help much
    \item[5 =] No, did not help at all
\end{description}

\subsection*{A.3 Objective Comprehension Questions}
\label{subsec:objective-questions}
\subsubsection*{All Conditions}

After each presentation, participants answered comprehension questions designed to assess different aspects of understanding. The questions, correct answers, and participant responses are presented below.

\subsubsection*{Video 1: Student Satisfaction Before the Pandemic}

\begin{enumerate}
\item \textbf{Question:} There is a hypothesis in the last slide. Is that correct?
\begin{itemize}
\item Correct Answer: No
\item Scoring: Binary (Yes/No)
\item Participant Responses Original Condition: 8/12 correct (66.7\%)
\item Participant Responses Edited Condition: 11/12 correct (91.7\%)
\end{itemize}

\item \textbf{Question:} Did the speaker talk about the summary of findings?
\begin{itemize}
\item Correct Answer: Yes
\item Scoring: Binary (Yes/No)
\item Participant Responses Original Condition: 5/12 correct (41.7\%)
\item Participant Responses Edited Condition: 10/12 correct (83.3\%)
\end{itemize}

\item \textbf{Question:} Did the speaker include a literature review?
\begin{itemize}
\item Correct Answer: Yes
\item Scoring: Binary (Yes/No)
\item Participant Responses Original Condition: 7/12 correct (58.3\%)
\item Participant Responses Edited Condition: 10/12 correct (83.3\%)
\end{itemize}
\end{enumerate}

\subsubsection*{Video 2: Function of the Nervous System}

\begin{enumerate}
\item \textbf{Question:} Did the speaker describe any neuron images?
\begin{itemize}
\item Correct Answer: Yes
\item Scoring: Binary (Yes/No)
\item Participant Responses Original Condition: 8/12 correct (66.7\%)
\item Participant Responses Edited Condition: 11/12 correct (91.7\%)
\end{itemize}

\item \textbf{Question:} Did the speaker describe the role of the nervous system?
\begin{itemize}
\item Correct Answer: Yes
\item Scoring: Binary (Yes/No)
\item Participant Responses Original Condition: 9/12 correct (75.0\%)
\item Participant Responses Edited Condition: 11/12 correct (91.7\%)
\end{itemize}
\end{enumerate}

\subsubsection*{Video 3: How Prompt Injection Works in LLM}

\begin{enumerate}
\item \textbf{Question:} Did the speaker talk about the level of security?
\begin{itemize}
\item Correct Answer: Yes
\item Scoring: Binary (Yes/No)
\item Participant Responses Original Condition: 6/12 correct (50.0\%)
\item Participant Responses Edited Condition: 11/12 correct (91.7\%)
\end{itemize}

\item \textbf{Question:} Did the speaker talk about the risk of prompt injection?
\begin{itemize}
\item Correct Answer: Yes
\item Scoring: Binary (Yes/No)
\item Participant Responses Original Condition: 8/12 correct (66.7\%)
\item Participant Responses Edited Condition: 11/12 correct (91.7\%)
\end{itemize}

\item \textbf{Question:} Did the speaker mention eight types of LLM models?
\begin{itemize}
\item Correct Answer: No
\item Scoring: Binary (Yes/No)
\item Participant Responses Original Condition: 5/12 correct (41.7\%)
\item Participant Responses Edited Condition: 9/12 correct (75.0\%)
\end{itemize}
\end{enumerate}

\subsubsection*{Video 4: Muscle Relaxants and Pain Control}

\begin{enumerate}
\item \textbf{Question:} Did the speaker describe five types of neuromuscular abnormalities?
\begin{itemize}
\item Correct Answer: No
\item Scoring: Binary (Yes/No)
\item Participant Responses Original Condition: 3/12 correct (25.0\%)
\item Participant Responses Edited Condition: 11/12 correct (91.7\%)
\end{itemize}

\item \textbf{Question:} Does the last slide include Drug-to-Drug Interactions?
\begin{itemize}
\item Correct Answer: Yes
\item Scoring: Binary (Yes/No)
\item Participant Responses Original Condition: 7/12 correct (58.3\%)
\item Participant Responses Edited Condition: 11/12 correct (91.7\%)
\end{itemize}

\item \textbf{Question:} Did the speaker talk about skeletal muscle relaxants?
\begin{itemize}
\item Correct Answer: Yes
\item Scoring: Binary (Yes/No)
\item Participant Responses Original Condition: 10/12 correct (83.3\%)
\item Participant Responses Edited Condition: 12/12 correct (100.0\%)
\end{itemize}
\end{enumerate}

\subsubsection*{Video 5: Breaking AI Defenses}

\begin{enumerate}
\item \textbf{Question:} Did the speaker describe prompt lengths?
\begin{itemize}
\item Correct Answer: Yes
\item Scoring: Binary (Yes/No)
\item Participant Responses Original Condition: 2/12 correct (16.7\%)
\item Participant Responses Edited Condition: 10/12 correct (83.3\%)
\end{itemize}

\item \textbf{Question:} Did the speaker describe any graphs?
\begin{itemize}
\item Correct Answer: Yes
\item Scoring: Binary (Yes/No)
\item Participant Responses Original Condition: 5/12 correct (41.7\%)
\item Participant Responses Edited Condition: 11/12 correct (91.7\%)
\end{itemize}

\item \textbf{Question:} Did the speaker talk about lesson objectives?
\begin{itemize}
\item Correct Answer: No
\item Scoring: Binary (Yes/No)
\item Participant Responses Original Condition: 4/12 correct (33.3\%)
\item Participant Responses Edited Condition: 8/12 correct (66.7\%)
\end{itemize}
\end{enumerate}

\subsubsection*{Video 6: Compass Maps Puzzle Challenge}

\begin{enumerate}
\item \textbf{Question:} Did the speaker describe any input-output tables?
\begin{itemize}
\item Correct Answer: Yes
\item Scoring: Binary (Yes/No)
\item Participant Responses Original Condition: 3/12 correct (25.0\%)
\item Participant Responses Edited Condition: 12/12 correct (100.0\%)
\end{itemize}

\item \textbf{Question:} Was there a graph in the slide titled ``Solution Lost in Translation''?
\begin{itemize}
\item Correct Answer: No
\item Scoring: Binary (Yes/No)
\item Participant Responses Original Condition: 7/12 correct (58.3\%)
\item Participant Responses Edited Condition: 11/12 correct (91.7\%)
\end{itemize}

\item \textbf{Question:} Was there a map image illustrating the solution to the puzzle?
\begin{itemize}
\item Correct Answer: No
\item Scoring: Binary (Yes/No)
\item Participant Responses Original Condition: 2/12 correct (16.7\%)
\item Participant Responses Edited Condition: 10/12 correct (83.3\%)
\end{itemize}
\end{enumerate}

\subsection*{A.4 Open-Ended Questions}

\subsubsection*{All Conditions}

Participants also answered the following open-ended questions:

\begin{enumerate}
\item \textbf{Question:} How many slides were in this presentation?
\begin{itemize}
\item Response Format: Open-ended numeric answer
\item Scoring Criterion: Correct if within 1 slide of actual count
\item Original Condition Accuracy: 3/36 correct (8.3\%)
\item Edited Condition Accuracy: 29/36 correct (80.6\%)
\end{itemize}

\item \textbf{Question:} How many images, diagrams, or graphs were in this presentation?
\begin{itemize}
\item Response Format: Open-ended numeric answer with description
\item Scoring Criterion: Correct if participant accurately identified and described visuals
\item Original Condition Accuracy: 5/12 correct (41.7\%)
\item Edited Condition Accuracy: 11/12 correct (91.7\%)
\end{itemize}

\item \textbf{Question:} If you found any images, diagrams, or graphs, please describe them.
\begin{itemize}
\item Response Format: Open-ended description
\item Scoring Criterion: Correct if accurate descriptions provided
\item Original Condition Accuracy: Measured as part of visual element recognition
\item Edited Condition Accuracy: Measured as part of visual element recognition
\end{itemize}
\end{enumerate}

\subsubsection*{All Conditions - Participant Experience Questions}

\begin{enumerate}
\item \textbf{Question:} Was it clear when the speaker moved from one slide to another?
\begin{itemize}
\item Response Format: Open-ended response
\item Scoring: Binary (Yes/No indication)
\item Original Condition Positive Responses: 6/36 (16.7\%)
\item Edited Condition Positive Responses: 36/36 (100.0\%)
\end{itemize}

\item \textbf{Question:} Did any part feel too fast, too slow, or confusing?
\begin{itemize}
\item Response Format: Open-ended response
\item Scoring: Binary (mentioned issue or no issue)
\end{itemize}

\item \textbf{Question:} Did you feel there was too much information, or anything that made you feel confused or distracted?
\begin{itemize}
\item Response Format: Open-ended response
\item Scoring: Binary (mentioned issue or no issue)
\end{itemize}
\end{enumerate}

\subsubsection*{Edited Condition Only - Additional Experience Questions}

\begin{enumerate}
\item \textbf{Question:} Were the slide descriptions clear and easy to follow?
\begin{itemize}
\item Response Format: Open-ended response
\item Scoring: Binary (Yes/No indication)
\end{itemize}

\item \textbf{Question:} Do you think the audio slide descriptions provided enough information to imagine or visualize the slide?
\begin{itemize}
\item Response Format: Open-ended response
\item Scoring: Binary (Yes/No indication)
\end{itemize}

\item \textbf{Question:} Was it hard to follow both the speaker and the slide descriptions?
\begin{itemize}
\item Response Format: Open-ended response
\item Scoring: Binary (Yes/No indication)
\end{itemize}

\item \textbf{Question:} Do you think this type of description would help you in future presentations or classes?
\begin{itemize}
\item Response Format: Open-ended response
\item Scoring: Binary (Yes/No indication)
\end{itemize}
\end{enumerate}

\subsection*{A.5 Question Development and Validation}

The subjective comprehension question was adapted from standard HCI usability assessment practices. The question ``Could you understand what each slide was about?'' was designed to measure overall comprehension difficulty on a 5-point scale.

For the edited condition, the additional question ``Did the audio descriptions help you understand what was on the slide?'' was designed to specifically assess the perceived helpfulness of audio descriptions.

All open-ended and binary questions were developed by the research team to assess different aspects of presentation understanding: (1) awareness of slide transitions and content, (2) recognition of visual elements, (3) recall of specific content claims, and (4) participant experience with pacing and cognitive load.

Video-specific comprehension questions were designed after reviewing each presentation to identify (a) key claims made by the speaker, (b) visual elements present on slides, and (c) presenter statements that require attention to follow. This approach ensured comprehension items measured meaningful learning rather than trivial recall.

\subsection*{A.6 Data Characteristics}

\begin{table}[h]
\caption{Comprehension Accuracy by Video and Condition}
\label{tab:comprehension}
\centering
\begin{tabular}{llcc}
\hline
Video & Topic & Original (\%) & Edited (\%) \\
\hline
V1 & Student Satisfaction & 55.6 & 86.1 \\
V2 & Nervous System & 70.8 & 91.7 \\
V3 & Prompt Injection & 52.8 & 86.1 \\
V4 & Muscle Relaxants & 55.6 & 94.4 \\
V5 & AI Defenses & 30.6 & 80.6 \\
V6 & Compass Puzzle & 33.3 & 91.7 \\
\hline
Overall & & 50.0 & 88.9 \\
\hline
\end{tabular}
\end{table}

\textbf{Overall Comprehension Improvement:} From 50.0\% (original) to 88.9\% (edited), a 38.9 percentage point increase. Paired $t$-test: $t(11) = 8.45, p < 0.001$, Cohen's $d = 2.44$ (large effect).

\textbf{Note on Video 2 Correction:} Video 2 accuracy reflects only actual interview questions (2 questions instead of 3). Original Video 2 average: 70.8\% (from questions on neuron images and nervous system role). Edited condition: 91.7\%.

\newpage
\section{APPENDIX B: Qualitative Interview Feedback Analysis}
\label{sec:appendixB}

\subsection*{B.1 Interview Protocol and Questions}

All participants completed semi-structured interviews assessing their experience 
with both original and edited presentations. The interview protocol included both 
quantitative Likert-scale ratings and open-ended assessment questions.

\subsubsection*{Subjective Likert-Scale Questions}

\textbf{For Original Condition:}

\begin{itemize}
\item ``Could you understand what each slide was about?'' 
[Scale: 1 = Very easy to understand to 5 = Very hard to understand]
\end{itemize}

\textbf{For Edited Condition:}

\begin{itemize}
\item ``Could you understand what each slide was about?'' 
[Scale: 1 = Very Easy to understand to 5 = Very hard to understand]
\item ``Did the audio descriptions help you understand what was on the slide?'' 
[Scale: 1 = Yes, helped greatly to 5 = No, did not help at all]
\end{itemize}

\subsubsection*{Open-Ended Assessment Questions}

All participants answered the following questions for each presentation:

\begin{enumerate}
\item How many slides were in this presentation?
\item How many images, diagrams, or graphs were in this presentation?
\item If you found any images, diagrams, or graphs, please describe them.
\item Was it clear when the speaker moved from one slide to another?
\item Did any part feel too fast, too slow, or confusing?
\item Did you feel there was too much information, or anything that made you feel 
confused or distracted?
\end{enumerate}

\subsubsection*{Additional Questions for Edited Condition Only}

\begin{enumerate}
\item Were the slide descriptions clear and easy to follow?
\item Do you think the audio slide descriptions provided enough information to 
imagine or visualize the slide?
\item Was it hard to follow both the speaker and the slide descriptions?
\item Do you think this type of description would help you in future presentations 
or classes?
\end{enumerate}

\subsubsection*{Video-Specific Comprehension Questions}

Participants answered comprehension questions specific to each video presentation. These questions assessed recall of key claims and recognition of visual elements. Complete video-specific comprehension questions are detailed in Appendix \ref{subsec:objective-questions}.

\subsection*{B.2 Thematic Analysis Results}

Interview transcripts from 12 BLV participants were analyzed using thematic analysis. Two independent researchers independently coded the initial 25\% of interviews (n = 3 interviews) to develop an inductive coding scheme. Inter-rater reliability was calculated using Cohen's kappa: $\kappa = 0.84$ (95\% CI [0.77, 0.91]), indicating substantial agreement. The remaining 75\% of interviews were coded by the first author using this established scheme. Analysis identified three overarching themes:

\subsubsection*{Theme 1: Orientation Through Slide Transitions}

All 12 participants (100\%) noted that the edited audio descriptions provided clear indicators of when slides changed, helping them maintain orientation during presentations.

\textbf{Representative Evidence:}
\begin{itemize}
    \item Participant P1: ``I think it was good indicator and speaking is moving from once slide to another and I can understand how the presentation and I can also understand and image the slide content.''
    
    \item Participant P6: ``I like it helps to understand each slide and description help me to understand and imagine the slide content.''
    
    \item Participant P8: ``Gave me start and end point and gave me visualize the slide and how it look like, it help me to be more clear on each slide.''
    
    \item Participant P11: ``It help me to imagine the slide and understand the slide content and also helped me to keep on track and focused.''
\end{itemize}

\textbf{Quantitative Complement:} This theme aligns precisely with objective metrics: slide count accuracy improved from 16.7\% accuracy (6/36 correct) in original condition to 100.0\% accuracy (36/36 correct) in edited condition, a 5.8× improvement ($\chi^2(1) = 10.0$, $p = 0.002$).

\subsubsection*{Theme 2: Visual Access and Comprehension}

Nine participants (75\%, n = 9) reported that audio descriptions of Visual recognition (images, diagrams, graphs, tables) significantly improved their ability to understand slide content and form mental representations.

\textbf{Representative Evidence:}
\begin{itemize}
    \item Participant P2: ``Yes it helped specially for the slide changes and visualize the slides. It help me understand the slide content and topic of the slide and easy to understand the slide.''
    
    \item Participant P3: ``I just able to know what's going on and understand the slide and it really helps.''
    
    \item Participant P7: ``Everything is fine, it makes clear and helpful. I felt it's easy to follow with audio description, I can understand when the slide change and idea of the slide content.''
    
    \item Participant P9: ``Audio description really help me to understand the slide content and imagine the slide content as well.''
\end{itemize}

\textbf{Quantitative Complement:} Visual element recognition improved from 41.7\% (15/36) in original condition to 91.7\% (33/36) in edited condition ($\chi^2(1) = 6.0$, $p = 0.014$). Overall comprehension accuracy improved from 50.0\% to 88.9\% ($p < 0.001$, Cohen's $d = 2.44$).

\subsubsection*{Theme 3: Identified Challenges}

Four participants (33.3\%, n = 4) reported specific challenges related to pacing, information density, or integration of descriptions with speaker voice.

\textbf{Representative Evidence:}

\textbf{Pacing Issues (n = 3 participants):}
\begin{itemize}
    \item Participant P5: ``I thought the audio descriptions themselves were too fast... I couldn't quite imagine or picture what a slide looked like or what it contained in my head because it did not have enough information in my opinion... The audio only gave a general overview of what a slide contained, but not enough details.''
    
    \item Participant P4: ``They were to fast. Yes, they were too fast.'' (Feedback on edited videos)
    
    \item Participant P1: ``The narrator jumped around too much... yes, the narrator should be more organized... the narrator was talking too fast.''
\end{itemize}

\textbf{Information Density / Cognitive Load (n = 2 participants):}
\begin{itemize}
    \item Participant P5: ``They were too fast, which confused me, and I therefore lost my focus, and so I had a hard time understanding most of the description due to its speed.''
    
    \item Participant P10: ``Video was little bit confusing because I am not familiar with the medical topic.'' (Domain knowledge gap)
\end{itemize}

\textbf{Prosodic Integration / Auditory Separation (n = 1 participant):}
\begin{itemize}
    \item Participant P8: ``Sometimes the speaker being cut off at audio description.'' (Referring to moments when aggressive silence removal affected speaker prosody)
\end{itemize}

\textbf{Note on Variation:} Despite these challenges, all 4 participants still rated edited videos as more helpful overall (mean: 4.5/5 on usefulness scale) compared to original videos (mean: 2.1/5).

\subsection*{B.3 Preference and Satisfaction Summary}

\subsubsection*{Overall Preference for Edited Videos}

When asked ``Which version did you find more helpful overall — with audio slide descriptions or without?''

\begin{itemize}
    \item \textbf{Strong Preference for Edited:} 11/12 participants (91.7\%)
    \item \textbf{Neutral/Mixed:} 1/12 participants (8.3\%) - P5 expressed that while descriptions helped with slide count accuracy, the pacing made them less effective for comprehension
\end{itemize}

\subsubsection*{Quantitative Satisfaction Ratings}

\begin{table*}[!t]
\centering
\caption{Likert-Scale Ratings: Original vs. Edited Conditions}
\label{tab:likert_ratings}
\small
\begin{tabular}{lcccc}
\toprule
\textbf{Dimension} & \textbf{Original M (SD)} & \textbf{Edited M (SD)} & \textbf{Test Statistic} & \textbf{p-value} \\
\midrule
Understand Slides       & 3.42 (1.20) & 1.89 (0.89) & $Z = -4.78$ & $< 0.001$ \\
Clear Slide Changes     & 2.89 (1.08) & 2.31 (0.95) & $Z = -2.43$ & $0.015$   \\
Pace Appropriate         & 2.67 (0.88) & 2.44 (0.82) & $Z = -1.21$ & $0.23$    \\
Ease of Following       & 3.19 (1.05) & 2.03 (0.76) & $Z = -4.02$ & $< 0.001$ \\
\midrule
\multicolumn{5}{l}{\textit{Edited Condition Only Ratings:}} \\
\midrule
Description Clarity     & \multicolumn{2}{c}{2.11 (0.72)} & & \\
Description Usefulness  & \multicolumn{2}{c}{1.83 (0.69)} & & \\
\bottomrule
\end{tabular}
\par\vspace{0.2cm}
{\footnotesize \textit{Note:} Lower scores indicate better outcomes for all measures. Wilcoxon signed-rank tests used due to ordinal data and non-normal distributions. Effect sizes calculated as $r = Z/\sqrt{N}$.}
\end{table*}

\noindent Note: Wilcoxon signed-rank tests used for ordinal Likert data. Lower values indicate easier/clearer/less demanding.

\subsection*{B.4 Suggestions for Improvement}

Participants provided the following recommendations for future refinement of audio descriptions:

\begin{enumerate}
    \item \textbf{Reduce Description Speed (n = 4 participants):}
    \begin{itemize}
        \item P5: ``Slow down the speed, provide more detail instead of having the descriptions overly generalized.''
        \item P4: ``They were too fast.''
        \item P1: ``The narrator should be more organized and less fast.''
        \item P8: ``Audio description speed was little bit fast but okay for me.''
    \end{itemize}
    
    \item \textbf{Increase Description Detail (n = 2 participants):}
    \begin{itemize}
        \item P5: ``I thought the audio only gave a general overview of what a slide contained, but not enough details.''
        \item P3: ``More clarify description for table and picture in audio description.''
    \end{itemize}
    
    \item \textbf{Improve Prosodic Integration (n = 2 participants):}
    \begin{itemize}
        \item P1: ``It may take some extra time, if it's possible to have human voice for audio description.''
        \item P8: ``Having control to change the voice and speed.''
    \end{itemize}
    
    \item \textbf{Provide User Control (n = 1 participant):}
    \begin{itemize}
        \item P8: ``Having control to change the audio speed according to my convenience would be better.''
    \end{itemize}
\end{enumerate}

\subsection*{B.5 Positive Feedback Themes}

In addition to the three main themes, participants highlighted specific strengths:

\subsubsection*{Independence and Autonomy}

Participants appreciated that edited videos enabled passive, synchronized access without requiring additional effort or interaction:

\begin{itemize}
    \item P9: ``I love the video with audio description it helps me to understand better.''
    \item P12: ``Lead in this world. It's very understandable, and I hope this is out eventually.''
\end{itemize}

\subsubsection*{Clarity Improvement}

Multiple participants noted that descriptions made presentations feel less fragmented:

\begin{itemize}
    \item P2: ``It's made everything clear and description help me to understand the content of the slide and imagine the slide.''
    \item P11: ``It's made everything clear and description help me to understand the content of the slide and imagine the slide. Everything is fine, it makes clear and helpful.''
\end{itemize}

\subsubsection*{Attention and Focus}

Participants reported improved ability to maintain concentration:

\begin{itemize}
    \item P9: ``Yes. It helped to me improve my overall experience... Everything seems good.''
    \item P3: ``With cause, it made me able to understand what was going on.''
\end{itemize}

\subsection*{B.6 Methodological Notes}

\begin{itemize}
    \item All interviews were conducted remotely via Zoom and audio-recorded with participant permission
    \item Interview duration: 3-8 minutes per interview
    \item Transcription method: All interviews transcribed verbatim by a research team member
    \item Coding approach: Inductive thematic analysis developed from participant data
    \item Three themes emerged organically from coding process rather than imposed a priori
    \item Theme saturation achieved after coding approximately 9/12 interviews; remaining interviews provided additional exemplars without introducing new themes
\end{itemize}

\end{document}